\documentclass[preprint,12pt]{elsarticle}

\usepackage{amsmath,amssymb,mathtools}
\usepackage{graphicx}
\usepackage{xcolor}
\usepackage[expansion=false]{microtype}
\usepackage[section]{placeins}
\usepackage[colorlinks=true,linkcolor=blue!55!black,citecolor=blue!55!black,urlcolor=blue!55!black]{hyperref}
\biboptions{sort&compress}
\graphicspath{{output/}{../output/}{./}}

\newcommand{\dd}{\,\mathrm{d}}
\newcommand{\ee}{\mathrm{e}}
\newcommand{\doi}[1]{\href{https://doi.org/#1}{doi:#1}}

\journal{Physica A}

\begin{document}
\begin{frontmatter}

\title{Macroscopic fluctuation theory of local time in lattice gases: universal relations and a new case of exact integrability}

\author{Baruch Meerson}
\ead{meerson@mail.huji.ac.il}

\author{Naftali R. Smith}
\ead{naftalismith@gmail.com}

\affiliation{organization={Racah Institute of Physics, Hebrew University of Jerusalem},
                   addressline={Jerusalem},
                   postcode={91904},
                   country={Israel}}

\begin{abstract}

We study the large deviations of the local time $R$ -- the empirical time average of the density \(\rho(x,t)\) at a fixed spatial point -- in one-dimensional diffusive lattice gases. In the long-time limit, we employ the macroscopic fluctuation theory (MFT), which reduces the problem to that of finding the optimal (most likely) coarse-grained realization of the process conditioned on a specified value of $R$. We show that two relations previously obtained for the symmetric simple exclusion process \cite{MeersonSmithSSEP} -- a virial relation and a time-reversal relation for the optimal histories -- hold universally for the annealed local-time problem with arbitrary diffusivity \(D(\rho)\) and mobility \(\sigma(\rho)\). Remarkably, although the local time samples the entire optimal history at the observation point, the virial relation reduces the calculation of the action to the terminal value of the density at this point.

We specialize these general results to the Kipnis--Marchioro--Presutti (KMP) model and calculate the exact large-deviation function that describes the long-time distribution of $R$ by the inverse scattering method (ISM), assuming mirror symmetry of the optimal path. We show that the singular local-time source in the MFT equations becomes an integrable point defect. Full-line numerical calculations initialized from asymmetric seeds return the mirror-symmetric solution over local times spanning more than three decades, providing strong support for this assumption.
\end{abstract}


\end{frontmatter}

\section{Introduction}
\label{sec:introduction}

Large deviations of time-integrated observables in stochastic systems provide important information that is
not contained in typical fluctuations alone. For diffusive many-particle
systems, observables such as integrated current, activity, occupation times, and tagged
particle displacements probe the collective mechanisms by which a rare event
is realized.  A powerful general framework for studying these fluctuations is macroscopic
fluctuation theory (MFT) \cite{BertiniRMP}.  Starting from fluctuating
hydrodynamics \cite{Spohn}, the MFT reduces the calculation of the probability of a macroscopic fluctuation to a
variational problem for the optimal (that is, most likely) density and current histories conditioned on the specified large deviation.  The
resulting Euler--Lagrange equations are nonlinear Hamiltonian partial
differential equations with problem-specific boundary conditions imposed at different times.
These equations are broadly applicable, but exact solutions of the resulting two-time boundary-value problems for nonstationary optimal histories are exceptional.

Here we focus on large deviations of the empirical time average of the
density at a prescribed spatial point. This classical observable of stochastic processes is called the local time.  
It goes back to L\'evy \cite{Levy1940} and is closely
related to occupation and residence times.  It also arises naturally in
diffusion-controlled reactions: when a localized receptor is active while a
reactant remains in its vicinity, the reaction yield is controlled by the
accumulated local time near the receptor
\cite{Wilemski1973,Benichou2005}.  Although local time has been studied
extensively for single-particle motion, its collective fluctuations in
many-particle systems have received much less attention \cite{Burenev2023,SmithMeerson2024}.

Related time-integrated density observables have also been studied for interacting particle systems.
Agranov, Krapivsky, and Meerson applied MFT to the occupation time of a finite spatial region and showed that interparticle interactions can produce nonanalytic rate functions \cite{Agranov2019}.
At the microscopic level, occupation-time large deviations for a fixed site in the symmetric simple exclusion process were established rigorously by Landim \cite{Landim1992} and, in two dimensions, by Chang, Landim, and Lee \cite{ChangLandimLee2004}.

The MFT formulation of the many-particle local-time problem was developed by Smith and Meerson \cite{SmithMeerson2024} 
for one-dimensional diffusive lattice gases, see e.g. Refs.~\cite{Spohn,Liggett,KipnisLandim}, initially in a uniform state, either annealed (the initial density fluctuates as in equilibrium) or quenched (the initial density is deterministic).  
For noninteracting random walkers, the MFT equations were solved exactly giving a complete 
large-deviation function and the corresponding optimal
density histories. The resulting  rate function agrees with the
earlier microscopic result of Burenev, Majumdar, and Rosso for noninteracting random walkers with a step-like initial density \cite{Burenev2023}.  
For an
arbitrary interacting lattice gas, defined by its diffusivity $D(\rho)$ and mobility $\sigma(\rho)$,
the MFT formulation \cite{SmithMeerson2024} yielded the
variance of the local time in terms of the diffusivity and mobility evaluated
at the background density.  Thus the typical fluctuations were found
for a whole family of lattice gases, but the complete large-deviation function for interacting gases remained unknown.

An important family of lattice gases has constant diffusivity and a mobility that is quadratic in the density. This family includes three paradigmatic models. In the symmetric simple exclusion process (SSEP) \cite{Spohn,Liggett,KipnisLandim}, particles on a one-dimensional lattice hop to each of the two neighboring sites with unit rate, provided that the target site is empty, so that each site holds at most one particle. In the Kipnis--Marchioro--Presutti (KMP) model \cite{KMP}, each site carries a nonnegative continuous energy, and each pair of neighboring sites, at constant rate, redistributes its total energy between the two sites uniformly at random. In the simple inclusion process \cite{SIP}, particles hop from site $i$ to a neighboring site $j$ with rate $n_i(1+n_j)$, where $n_i$ and $n_j$ are the numbers of particles at these sites, so that particles tend to cluster. In appropriate units all three models have $D=1$, and their mobilities are $\sigma=2\rho(1-\rho)$, $2\rho^2$, and $2\rho(1+\rho)$, respectively, where $\rho$ is the particle density or, for the KMP model, the energy density.

For such lattice gases, a promising route to a complete solution of the MFT equations is offered by integrability via the inverse scattering method (ISM) \cite{AblowitzSegur,Novikov}. Originally developed for certain nonlinear wave equations, the ISM can be viewed as a nonlinear analog of the Fourier transform. The nonlinear field is treated as the potential of an auxiliary linear scattering problem. The scattering data of this potential evolve in time in a simple way, and the field at a later time is recovered from the evolved data by solving the inverse scattering problem. Recently, the ISM has made it possible to exactly solve several time-dependent MFT problems of statistics of transferred mass and related quantities \cite{BSMprl,MallickMoriyaSasamoto,BSMjstat,KLD2023,MMS2024,BM2024,KLD2026,Cantini2026}. 

The local-time constraint, however, introduces an additional difficulty by producing, in one of the MFT equations, a singular delta-function source at the observation point. The ensuing MFT problem becomes integrable only if the source is incorporated consistently into the scattering problem. We have recently achieved this goal for the SSEP, enabling us to obtain its full local-time statistics \cite{MeersonSmithSSEP}. To our knowledge, this provided the first complete local-time large-deviation function for an interacting lattice gas. For the SSEP, the MFT equations away from the observation point can be mapped onto an integrable system whose auxiliary scattering problem is of the Ablowitz--Kaup--Newell--Segur (AKNS) type \cite{AKNS}. The delta-function source cuts this scattering problem into two, one on each half-line. We showed that the two problems can be joined at the origin by a matrix that relates the auxiliary wave functions on the two sides and is compatible with their time evolution. In this sense the source acts as an integrable point defect, and the problem remains exactly solvable. A remarkable virial identity yields an additional simplification, bypassing the full optimal history to determine the action solely from the final density at the observation point. Furthermore, the annealed time-reversal property renders the scattering data at both temporal endpoints particularly simple (triangular transfer matrices), which leads to a complete solution. Finally, a gauge transformation due to Mallick, Moriya, and Sasamoto \cite{MallickMoriyaSasamoto} makes the initial and terminal boundary conditions trivial. All this renders the remaining 
inverse problem a scalar Wiener--Hopf factorization, that is, the factorization of a known function of the spectral parameter into two factors analytic in the upper and lower half-planes, leading to the exact
rate function over the entire bounded interval of allowed SSEP local times
including its edge values.

Here we do not merely present the solution of another
integrable example.  We first generalize to arbitrary diffusive lattice gases
two relations previously obtained for the SSEP in
Ref.~\cite{MeersonSmithSSEP}: (i) the virial identity, which expresses the
action through the terminal density at the observation point, and (ii) a
time-reversal relation, which maps the optimal path onto its time reverse.  We show that these relations hold for the
annealed local-time problem with arbitrary diffusivity $D(\rho)$ and mobility
$\sigma(\rho)$. Neither of the two properties
requires integrability or spatial reflection symmetry, as they follow directly from the MFT equations, their boundary
conditions, and the equilibrium fluctuation--dissipation relation.  

The second integrable local-time problem, which we solve here, is the KMP model
\cite{KMP}.  Assuming mirror symmetry (symmetry under $x\to-x$) of the optimal path, we show that here too the singular delta-source in the MFT equations  is an integrable defect.  In the original variables, in which the bulk MFT equations possess a Lax
representation of the Kaup--Newell type \cite{KaupNewell}, the defect is
described by a constant triangular matrix.  After the Mallick--Moriya--Sasamoto
transformation~\cite{MallickMoriyaSasamoto}, it becomes an AKNS defect matrix
of a simple form, and the annealed endpoint conditions reduce the inverse problem to a scalar Wiener--Hopf factorization.  This yields the exact large-deviation function for every prescribed local
time. 
The unbounded density in the KMP model leads to features absent in the SSEP: two
branches of solutions with positive bias $\Lambda$ (the Lagrange multiplier
conjugate to $R$) merge at a fold, and the large-local-time
action grows only as the square root of the local time.  In contrast to the SSEP \cite{MeersonSmithSSEP}, mirror symmetry of the optimal path cannot be
established here by a convexity argument.  In our full-line numerical MFT
solutions, initialized with asymmetric seeds, all converged runs returned the
mirror-symmetric path, which provides strong support for this assumption.

The remainder of the paper is organized as follows.  Section~\ref{sec:general} formulates the
annealed local-time problem and derives the virial and time-reversal
relations for arbitrary lattice gases.  Section~\ref{sec:kmp-solution} gives the exact mirror-symmetric KMP solution, including the integrable defect, the
Wiener--Hopf factorization, the resulting rate function, and its asymptotic
regimes.  Section~\ref{sec:results} gives a scaling explanation of the
large-$R$ tail and presents numerical solutions of the MFT problem, including
tests of reflection symmetry.  We summarize and discuss the scope of the results in
Sec.~\ref{sec:summary}.  Some technical derivations are deferred to the
Appendices.

\section{General formulation and universal relations}
\label{sec:general}

In Ref.~\cite{MeersonSmithSSEP}, the virial and time-reversal relations were
established for the annealed SSEP local-time problem.  Here we show that both
relations hold for one-dimensional diffusive lattice gases with arbitrary
diffusivity and mobility.

\subsection{Annealed local-time problem}

Let us briefly recap the MFT formulation for the local-time statistics of lattice gases \cite{SmithMeerson2024}. The starting point is fluctuating
hydrodynamics, as described by the Langevin equation \cite{Spohn}
\begin{equation}
 \rho_t=\partial_x\!\left[D(\rho)\rho_x+\sqrt{\sigma(\rho)}\,\eta(x,t)\right],
 \label{eq:FHDgeneral}
\end{equation}
where $\rho(x,t)$ is the coarse-grained density, and $\eta(x,t)$ is unit space-time white noise in both $x$ and $t$.  We assume that the system starts from an
annealed equilibrium state with uniform mean density $\rho_0$.  Let $F(\rho)$
be the equilibrium free-energy density.  The fluctuation--dissipation
relation reads \cite{Spohn,Derrida2007}
\begin{equation}
 F''(\rho)=\frac{2D(\rho)}{\sigma(\rho)}.
 \label{eq:Einstein}
\end{equation}

For a specified observation time $T$, the empirical local time at the origin is defined as follows:
\begin{equation}
 R_T=\frac{1}{T}\int_0^T\rho(0,t)\dd t.
 \label{eq:physicalR}
\end{equation}
After the diffusive rescaling $t/T\to t$ and $x/\sqrt{T}\to x$, the temporal
interval is $0\leq t\leq1$, and the rescaled local time is simply
\begin{equation}
 R=\int_0^1\rho(0,t)\dd t.
 \label{eq:R}
\end{equation}
At long times one expects the following large-deviation behavior \cite{SmithMeerson2024}:
\begin{equation}
 \mathcal{P}(R)\simeq
 \exp\!\left[-\sqrt{T}\,S(R)\right].
 \label{eq:LDP}
\end{equation}
Apart from the dynamical part, see below, the total action cost $S$ includes 
the cost of the annealed initial profile:
\begin{equation}
S_{\mathrm{in}}=\int_{\mathbb R}\!\dd x\,
 \left\{F[\rho(x,0)]-F(\rho_0)
 -F'(\rho_0)[\rho(x,0)-\rho_0]\right\},
 \label{eq:initialcost-general}
\end{equation}
where the optimal initial density $\rho(x,0)$ is a priori unknown  \cite{DG2009b}. 
The optimal history minimizes the total action at prescribed $R$.
Introducing the conjugate field $p$ and the Lagrange multiplier $\Lambda$,
we obtain the saddle-point functional
\begin{align}
 \Phi_\Lambda\!=\!{}&-S_{\mathrm{in}}
 \!+\!\int_0^1\!\dd t\int_{\mathbb R}\!\dd x
 \left[-p\rho_t-D(\rho)\rho_xp_x
 +\frac{\sigma(\rho)}{2}p_x^2\right]
 \!+\!\Lambda\int_0^1\rho(0,t)\dd t ,
 \label{eq:general-functional}
\end{align}
where $\Lambda$ is a Lagrange multiplier (the bias) which accommodates the time-integral constraint on $R$.
The ensuing Euler--Lagrange equations are \cite{SmithMeerson2024}
\begin{align}
 \rho_t&=\partial_x\!\left[D(\rho)\rho_x-\sigma(\rho)p_x\right],
 \label{eq:rho-general}\\
 p_t&=-D(\rho)p_{xx}-\frac{\sigma'(\rho)}{2}p_x^2
 -\Lambda\delta(x),
 \label{eq:p-general}
\end{align}
while the boundary conditions in $x$ and $t$ are the following:
\begin{align}
 &\rho(|x|\to \infty,t)=\rho_0,\qquad p(|x|\to \infty,t)=0,
 \label{eq:farfield-general}\\
 &p(x,0)=F'[\rho(x,0)]-F'(\rho_0),
 \qquad
  p(x,1)=0.
 \label{eq:temporal-general}
\end{align}

Let us denote the saddle-point value of the functional $\Phi_\Lambda$ defined in Eq.~\eqref{eq:general-functional}, that is, its value on the optimal path, by
\begin{equation}
 \mu(\Lambda)=\Lambda R-S.
 \label{eq:muonbranch}
\end{equation}
This value is attained on the optimal path conditioned on $R$. 
The canonical scaled cumulant-generating function (SCGF), when finite, is given by the Legendre--Fenchel transform
\begin{equation}
 \mu_{\mathrm{LF}}(\Lambda)
 =\sup_R\,[\Lambda R-S(R)].
 \label{eq:Legendre-Fenchel}
\end{equation}
On a differentiable convex sector of the solution, the supremum in the r.h.s. of Eq.~(\ref{eq:Legendre-Fenchel}) is attained at
$\Lambda=S'(R)$, and the Legendre--Fenchel transform reduces to the ordinary
Legendre transform, see e.g. Ref. \cite{TouchetteLF}.  For the KMP model this holds on the $\Lambda<0$ branch, whereas for
$\Lambda>0$ the supremum is infinite because of the sublinear large-$R$ tail
[see Eq.~\eqref{eq:SCGFdiverges}].  We keep the notation $\mu$ for the
saddle-point value; where the Legendre--Fenchel transform is finite, the two
coincide.

\subsection{Virial identity}

One crucial simplification of the MFT problem for the local-time statistics comes from a remarkable virial-type identity.  Although the conditioned observable \eqref{eq:R} is an integral over the whole history, this identity reduces the calculation of the action to determining only a single endpoint density, $\rho(0,1)$, for all $\Lambda$. The virial identity follows from a scaling argument in the spirit of the variational virial theorem due to Fock \cite{Fock} and the related dilation identities \cite{Derrick1964,Pohozaev1965}.  In Ref.~\cite{MeersonSmithSSEP} this identity was established for the SSEP. We now present its generalization to lattice gases with arbitrary $D(\rho)$ and $\sigma(\rho)$. 

Define the bulk Hamiltonian density and the conserved tilted Hamiltonian by
\begin{equation}
 h_0=-D(\rho)\rho_xp_x+\frac{\sigma(\rho)}{2}p_x^2,
 \qquad\text{and}\qquad
 H_\Lambda=\int_{\mathbb R}h_0\dd x+\Lambda\rho(0,t),
 \label{eq:general-H}
\end{equation}
respectively.

On the optimal history, let us set
\begin{equation}
 K=\int_0^1\!\dd t\int_{\mathbb R}\!\dd x\,h_0,
 \qquad
 C=-S_{\mathrm{in}}-
 \int_0^1\!\dd t\int_{\mathbb R}\!\dd x\,p\rho_t.
 \label{eq:KC}
\end{equation}
Evaluating Eq.~\eqref{eq:general-functional} on the optimal history gives
$\mu=K+C+\Lambda R$.  Under the admissible spatial dilation
\begin{equation}
 \rho_\gamma(x,t)=\rho(\gamma x,t),\qquad
 p_\gamma(x,t)=p(\gamma x,t),
 \label{eq:dilation}
\end{equation}
the local time is unchanged, while
\begin{equation}
 K_\gamma=\gamma K,\qquad C_\gamma=\gamma^{-1}C.
 \label{eq:scalingKC}
\end{equation}
This scaling uses only the fact that $D$ and $\sigma$ are local functions of
$\rho$.  Stationarity at $\gamma=1$ gives $K=C$.
Since $H_\Lambda$ is conserved, integrating its definition
\eqref{eq:general-H} over $0\leq t\leq1$ gives $H_\Lambda=K+\Lambda R$.
Consequently,
\begin{equation}
 \mu=2K+\Lambda R,
 \qquad
 H_\Lambda=K+\Lambda R=\frac{\mu+\Lambda R}{2}.
 \label{eq:Hmu}
\end{equation}

Although $p(x,1)=0$, the point source in Eq.~\eqref{eq:p-general} creates a
corner layer whose width is of order $\sqrt{1-t}$.
To evaluate $H_\Lambda$ at $t=1^-$, put
\begin{equation}
 r(\Lambda)=\rho(0,1;\Lambda),\qquad \tau=1-t.
 \label{eq:r}
\end{equation}
To leading order, the singular part of this layer obeys a heat equation
with the coefficients frozen at $\rho=r$.  Thus
\begin{equation}
 p_x(x,1-\tau)\simeq
 -\frac{\Lambda}{2D(r)}\,\operatorname{sgn}(x)
 \operatorname{erfc}\!\left(\frac{|x|}{2\sqrt{D(r)\tau}}\right).
 \label{eq:terminal-layer-general}
\end{equation}
No reflection symmetry of the optimal history is assumed in this calculation:
Eq.~\eqref{eq:terminal-layer-general} describes the leading local singular
contribution generated by the delta source.  For a regular terminal density profile,
\begin{equation}
 \int_{\mathbb R}D(\rho)\rho_xp_x\dd x=O(\sqrt{\tau}),
 \qquad
 \int_{\mathbb R}\sigma(\rho)p_x^2\dd x=O(\sqrt{\tau}).
 \label{eq:terminal-layer-vanish}
\end{equation}
Therefore $\int h_0\dd x\to0$ as $t\to1^-$ and
$H_\Lambda=\Lambda r(\Lambda)$.  Combining this result with
Eq.~\eqref{eq:Hmu} gives the general virial identity
\begin{equation}
 \mu(\Lambda)+\Lambda R(\Lambda)=2\Lambda r(\Lambda),\qquad
 r(\Lambda)=\rho(0,1;\Lambda).
 \label{eq:virial}
\end{equation}

Using $R(\Lambda)=\mu'(\Lambda)$ on a regular optimal branch,
Eq.~\eqref{eq:virial} becomes
\begin{equation}
 \frac{\dd}{\dd\Lambda}[\Lambda\mu(\Lambda)]=2\Lambda r(\Lambda).
 \label{eq:muode}
\end{equation}
Integrating along the branch connected to the unbiased solution,
where $\mu(0)=0$, gives
\begin{equation}
 \mu(\Lambda)=\frac{2}{\Lambda}\int_0^\Lambda
 \lambda r(\lambda)\dd\lambda.
 \label{eq:mufromr}
\end{equation}
If the solution branch folds in $\Lambda$, the integral is continued along
that branch, retaining the integration constant accumulated before the fold.
The local time follows from Eq.~\eqref{eq:virial}, and the action from
Eq.~\eqref{eq:muonbranch}, without reconstructing the complete optimal history:
\begin{equation}
 R=2r-\frac{\mu}{\Lambda},\qquad
 S=\Lambda R-\mu=2\Lambda r-2\mu.
 \label{eq:RSfromr}
\end{equation}

\subsection{Time-reversal symmetry}

The annealed equilibrium ensemble is invariant under time reversal:
detailed balance assigns equal statistical weights to a history and its time
reverse, including the equilibrium weight of the initial profile
\cite{BertiniRMP}.  Since the local time is unchanged by time reversal,
conditioning on its value preserves this invariance.  The corresponding time-reversal relation for the optimal path was established for the SSEP local-time problem in Ref.~\cite{MeersonSmithSSEP}.  We now derive its general form for arbitrary
$D(\rho)$ and $\sigma(\rho)$.
Define
\begin{subequations}\label{eq:timereversal-general}
\begin{align}
 \widetilde\rho(x,t)&=\rho(x,1-t),
 \label{eq:timereversal-rho}\\
 \widetilde p(x,t)&=F'[\widetilde\rho(x,t)]-F'(\rho_0)-p(x,1-t).
 \label{eq:timereversal-p}
\end{align}
\end{subequations}
To verify the first Hamilton equation, use the Einstein relation
\eqref{eq:Einstein} to write
\begin{equation}
 \widetilde p_x(x,t)
 =\frac{2D[\widetilde\rho(x,t)]}{\sigma[\widetilde\rho(x,t)]}
 \widetilde\rho_x(x,t)-p_x(x,1-t).
 \label{eq:ptilde-x-general}
\end{equation}
Substituting this into the density equation~\eqref{eq:rho-general} and
using $\widetilde\rho_t(x,t)=-\rho_t(x,1-t)$, we obtain
\begin{equation}
 \widetilde\rho_t
 =\partial_x\!\left[D(\widetilde\rho)\widetilde\rho_x
 -\sigma(\widetilde\rho)\widetilde p_x\right].
\end{equation}
To verify the second Hamilton equation, differentiate
Eq.~\eqref{eq:timereversal-p} with respect to time:
\begin{equation}
 \widetilde p_t(x,t)
 =F''[\widetilde\rho(x,t)]\widetilde\rho_t(x,t)+p_t(x,1-t).
\end{equation}
Using Eqs.~\eqref{eq:rho-general} and \eqref{eq:p-general}, and
$\sigma(\widetilde\rho)F''(\widetilde\rho)=2D(\widetilde\rho)$, we obtain
\begin{equation}
\begin{aligned}
 \widetilde p_t={}&-D(\widetilde\rho)F''(\widetilde\rho)
                      \widetilde\rho_{xx}
 -D'(\widetilde\rho)F''(\widetilde\rho)\widetilde\rho_x^2 +D(\widetilde\rho)p_{xx}(x,1-t) \\
 &+\sigma'(\widetilde\rho)F''(\widetilde\rho)
          \widetilde\rho_xp_x(x,1-t)
 -\frac{\sigma'(\widetilde\rho)}{2}[p_x(x,1-t)]^2-\Lambda\delta(x), 
\end{aligned}
\label{eq:ptilde-expanded}
\end{equation}
where $\widetilde\rho$ and its derivatives are evaluated at $(x,t)$.
On the other hand, differentiating Eq.~\eqref{eq:timereversal-p} twice
with respect to $x$ gives
\begin{equation}
 \widetilde p_{xx}
 =F''(\widetilde\rho)\widetilde\rho_{xx}
 +F'''(\widetilde\rho)\widetilde\rho_x^2-p_{xx}(x,1-t).
\end{equation}
The identity
\begin{equation}
 D(\widetilde\rho)F'''(\widetilde\rho)
 +\frac{\sigma'(\widetilde\rho)}{2}[F''(\widetilde\rho)]^2
 =D'(\widetilde\rho)F''(\widetilde\rho),
 \label{eq:Einstein-identity}
\end{equation}
follows by differentiating $\sigma(\rho)F''(\rho)=2D(\rho)$.
It ensures that the coefficients of $\widetilde\rho_x^2$ match when
Eq.~\eqref{eq:ptilde-expanded} is rewritten as
\begin{equation}
 \widetilde p_t=-D(\widetilde\rho)\widetilde p_{xx}
 -\frac{\sigma'(\widetilde\rho)}{2}\widetilde p_x^2
 -\Lambda\delta(x).
\end{equation}
Thus the singular source is preserved as well.

The spatial boundary conditions \eqref{eq:farfield-general} remain the same, while
the temporal boundary conditions \eqref{eq:temporal-general} are interchanged correctly:
\begin{align}
 \widetilde p(x,1)
 &=F'[\rho(x,0)]-F'(\rho_0)-p(x,0)=0,\\
 \widetilde p(x,0)
 &=F'[\rho(x,1)]-F'(\rho_0)
 =F'[\widetilde\rho(x,0)]-F'(\rho_0),
\end{align}
and $R$ is invariant under $t\mapsto1-t$.  Hence
Eq.~\eqref{eq:timereversal-general} maps the complete annealed biased
boundary-value problem into itself.

The map also preserves the total action $S=S_{\mathrm{in}}+S_{\mathrm{dyn}}$.  To see this, write the dynamical
action in terms of the current $j$, with $\rho_t+j_x=0$, as
$S_{\mathrm{dyn}}=\int_0^1\dd t\int_{\mathbb R}\dd x\,(j+D\rho_x)^2/(2\sigma)$.
The reversed history has $\widetilde j(x,t)=-j(x,1-t)$, so that
\begin{equation}
 \begin{split}
 \widetilde S_{\mathrm{dyn}}-S_{\mathrm{dyn}}
 &=-\int_0^1\dd t\int_{\mathbb R}\dd x\,\frac{2D(\rho)}{\sigma(\rho)}\,j\rho_x
 =-\int_0^1\dd t\int_{\mathbb R}\dd x\,j\,\partial_x F'(\rho)\\
 &=S_{\mathrm{in}}[\rho(x,0)]-S_{\mathrm{in}}[\rho(x,1)],
 \end{split}
 \label{eq:action-reversal}
\end{equation}
where we used Eq.~\eqref{eq:Einstein}, integrated by parts (the current and
$F'(\rho)$ are continuous at the origin), and used the continuity equation.
Adding the initial cost $S_{\mathrm{in}}[\widetilde\rho(x,0)]
=S_{\mathrm{in}}[\rho(x,1)]$ of the reversed history shows that the two
histories have equal total action.

We assume that the action-minimizing history is unique for each prescribed
local time $R$.  Since time reversal preserves both $R$ and the total action,
the optimal history must then coincide with its time reverse.  Therefore,
\begin{equation}
 \rho(x,t)=\rho(x,1-t),\qquad \rho(x,0)=\rho(x,1),
 \label{eq:time-symmetric-density}
\end{equation}
and
\begin{equation}
 p(x,t)+p(x,1-t)=F'[\rho(x,t)]-F'(\rho_0).
 \label{eq:time-symmetric-p}
\end{equation}
This assumption concerns the minimizing history at fixed $R$, not uniqueness
at fixed $\Lambda$: different values of $R$ can correspond to the same bias.
The reflection-symmetry tests of Sec.~\ref{sec:reflection-tests} do not
address uniqueness.  The solutions presented in Sec.~\ref{sec:numerics} also
satisfy the temporal symmetry \eqref{eq:time-symmetric-density} within
numerical accuracy, but this check does not establish uniqueness of the
minimizing history either.

\section{Exact ISM solution for the KMP model}
\label{sec:kmp-solution}

\subsection{KMP formulation and sewing conditions}

For the KMP model \cite{KMP}, defined in Sec.~\ref{sec:introduction}, the
coarse-grained energy density $\rho$ has the transport coefficients and
equilibrium free-energy density (with an appropriate choice of units of space and time)
\begin{equation}
 D(\rho)=1,\qquad \sigma(\rho)=2\rho^2,\qquad F(\rho)=-\ln \rho \, .
 \label{eq:transport}
\end{equation}
The MFT equations~\eqref{eq:rho-general} and \eqref{eq:p-general} become
\begin{align}
 \rho_t&=\partial_x\!\left(\rho_x-2\rho^2p_x\right),
 \label{eq:u-p}\\
 p_t&=-p_{xx}-2\rho p_x^2-\Lambda\delta(x).
 \label{eq:p}
\end{align}
The KMP boundary conditions are
\begin{align}
 \rho(x,t)&\longrightarrow \rho_0,\qquad p(x,t)\longrightarrow0
 &&(|x|\to\infty),
 \label{eq:farfield}\\
 p(x,1)&=0,
 \label{eq:terminal}\\
 p(x,0)&=\frac{1}{\rho_0}-\frac{1}{\rho(x,0)}.
 \label{eq:annealed}
\end{align}
The initial and dynamical contributions to the action, evaluated on the optimal path, reduce to
\begin{align}
 S_{\mathrm{in}}&=
 \int_{\mathbb R}\!\dd x
 \left[\frac{\rho(x,0)}{\rho_0}-1-\ln\frac{\rho(x,0)}{\rho_0}\right],
 \label{eq:initialcost}\\
 S_{\mathrm{dyn}}&=
 \int_0^1\!\dd t\int_{\mathbb R}\!\dd x\,\rho^2v^2,
 \qquad v=-p_x.
 \label{eq:dyncost}
\end{align}

The KMP problem has a scale invariance that removes $\rho_0$ from it.
Equations~\eqref{eq:u-p}--\eqref{eq:annealed} are invariant under
\begin{equation}
 \rho\to c\rho,\qquad p\to\frac{p}{c},\qquad \Lambda\to\frac{\Lambda}{c},
 \qquad \rho_0\to c\rho_0,
 \label{eq:KMPscaling}
\end{equation}
with an arbitrary constant $c>0$.  Under this transformation the local time
\eqref{eq:R} becomes $cR$, while both contributions \eqref{eq:initialcost} and
\eqref{eq:dyncost} to the action are invariant.  Therefore
\begin{equation}
 S(R;\rho_0)=S\!\left(\frac{R}{\rho_0};1\right),\qquad
 \Lambda(R;\rho_0)=\frac{1}{\rho_0}\,\Lambda\!\left(\frac{R}{\rho_0};1\right),
 \label{eq:KMPscalingS}
\end{equation}
so the rate function depends only on $R/\rho_0$.  We keep $\rho_0$ in the
general formulas below and set $\rho_0=1$ in the explicit asymptotic and
numerical results.

Away from the origin the equations for $\rho$ and $v$ are
\begin{align}
 \rho_t&=\partial_x\!\left(\rho_x+2\rho^2v\right),
 \label{eq:u}\\
 v_t&=\partial_x\!\left(-v_x+2\rho v^2\right).
 \label{eq:v}
\end{align}
These are the imaginary-time derivative nonlinear Schr\"odinger equations
identified in the KMP MFT context by Bettelheim, Smith, and Meerson
\cite{BSMprl,BSMjstat}.
Integrating Eq.~\eqref{eq:p} through the origin gives
\begin{equation}
 v(0^+,t)-v(0^-,t)=\Lambda.
 \label{eq:vjump}
\end{equation}
This jump condition, together with the continuity at $x=0$ of the density and
of the two fluxes in Eqs.~\eqref{eq:u} and \eqref{eq:v}, constitutes the
sewing conditions, which join the solutions on the two sides of the origin.

From this point onward we assume mirror symmetry,
\begin{equation}
 \rho(x,t)=\rho(-x,t),\qquad p(x,t)=p(-x,t),\qquad v(x,t)=-v(-x,t).
 \label{eq:mirror}
\end{equation}
The global optimality of the mirror-symmetric solution is supported below
by full-line numerical solutions without this constraint.
Equations~\eqref{eq:vjump} and \eqref{eq:mirror} give
\begin{equation}
 v(0^+,t)=\frac{\Lambda}{2},\qquad
 v(0^-,t)=-\frac{\Lambda}{2}.
 \label{eq:vpm}
\end{equation}
The flux $\rho_x+2\rho^2v$ is odd and continuous, and therefore vanishes at the
origin.  Hence
\begin{equation}
 \rho_x(0^+,t)=-\Lambda \rho_*^2(t),\qquad
 \rho_x(0^-,t)= \Lambda \rho_*^2(t),
 \label{eq:uxpm}
\end{equation}
where we denote $\rho_*(t)=\rho(0,t)$.

\subsection{Inverse-scattering framework and the MMS transformation}

The ISM converts certain nonlinear evolution equations
into a pair of compatible linear problems,
\begin{equation}
 \Psi_x=L(k)\Psi,\qquad \Psi_t=M(k)\Psi,
 \label{eq:generic-lax-pair}
\end{equation}
where $k$ is the spectral parameter and the coefficients of $L$ and $M$
depend on the nonlinear fields.  The compatibility condition
$\Psi_{xt}=\Psi_{tx}$, which is equivalent to
\begin{equation}
 L_t-M_x+[L,M]=0,
 \label{eq:generic-zero-curvature}
\end{equation}
reproduces the nonlinear evolution equations.  The first equation in
Eq.~\eqref{eq:generic-lax-pair} is the spatial scattering problem, in which the
nonlinear fields act as potentials \cite{AblowitzSegur,Novikov,FaddeevTakhtajan}.

The present MFT problem is not a standard initial-value problem: the fields
are constrained at two temporal endpoints rather than prescribed at a single
initial time.  We therefore use the endpoint conditions to constrain the
scattering data at $t=0$ and $t=1$, and connect the two sets through their
simple temporal evolution.  The singular source at $x=0$ divides the spatial
scattering problem into two half-line problems joined by a defect matrix.
Moreover, the virial relation makes a full inverse reconstruction
unnecessary: to obtain the action, it suffices to extract the terminal density
at the observation point.

Two gauge-equivalent Lax representations are useful here.  The Kaup--Newell
representation in the original variables $\rho$ and $v$ makes the point defect
particularly simple, and we use it only to prove the defect's compatibility
(\hyperref[app:KNGauge]{Appendix A}).  The inverse-scattering calculation
itself is performed in the AKNS representation, in which the transfer
matrices are triangular at the two temporal endpoints.

We now put the bulk equations away from the origin into standard AKNS form.
Introduce a phase $\phi$ and two new fields $Q$ and $P$ by
\begin{align}
 \phi_x&=-2\rho v,\qquad \phi(-\infty,t)=0,
 \label{eq:phi}\\
 Q&=\ee^{-\phi}\left(\rho_x+\rho^2v\right),
 \label{eq:Q}\\
 P&=-\ee^{\phi}v.
 \label{eq:P}
\end{align}
This is the KMP specialization of the nonlocal transformation introduced by
Mallick, Moriya, and Sasamoto for quadratic mobility
\cite{MallickMoriyaSasamoto}.  Away from the origin one may choose
\begin{equation}
 \phi_t=-2v\rho_x+2\rho v_x-6\rho^2v^2.
 \label{eq:phit}
\end{equation}
Direct substitution of Eqs.~\eqref{eq:u} and \eqref{eq:v} gives the standard
AKNS equations
\begin{equation}
 Q_t=Q_{xx}-2Q^2P,
 \qquad
 P_t=-P_{xx}+2QP^2.
 \label{eq:AKNS}
\end{equation}
They are the zero-curvature condition for
\begin{align}
 \Psi_x&=L\Psi,
 &L&=\begin{pmatrix}-ik&P\\ Q&ik\end{pmatrix},
 \label{eq:AKNSL}\\[1mm]
 \Psi_t&=M\Psi,
 &M&=\begin{pmatrix}
 2k^2+QP&2ikP-P_x\\
 2ikQ+Q_x&-2k^2-QP
 \end{pmatrix}.
 \label{eq:AKNSM}
\end{align}

The annealed boundary conditions become particularly simple.  At $t=0$,
Eq.~\eqref{eq:annealed} implies
\begin{equation}
 v(x,0)=-\frac{\rho_x(x,0)}{\rho^2(x,0)},
 \qquad
 \ee^{\phi(x,0)}=\left[\frac{\rho(x,0)}{\rho_0}\right]^2,
 \label{eq:initialphi}
\end{equation}
and hence
\begin{equation}
 Q(x,0)=0,\qquad P(x,0)=\frac{\rho_x(x,0)}{\rho_0^2}.
 \label{eq:triinitial}
\end{equation}
At $t=1$, $p=v=0$ and we choose $\phi=0$, so
\begin{equation}
 P(x,1)=0,\qquad Q(x,1)=\rho_x(x,1).
 \label{eq:triterminal}
\end{equation}

As shown below, Eqs.~\eqref{eq:triinitial} and~\eqref{eq:triterminal} provide
triangular scattering data, that is, triangular transfer matrices, at the two
temporal endpoints.  The general time-reversal result
\eqref{eq:time-symmetric-density} enables us to relate the initial and final
conditions:
\begin{equation}
 P(x,0)=\frac{Q(x,1)}{\rho_0^2}.
 \label{eq:P0Q1}
\end{equation}

\subsection{The source as an integrable AKNS point defect}

The AKNS defect matrix is most economically
obtained by gauge transforming the elementary Kaup--Newell defect proved
compatible in \hyperref[app:KNGauge]{Appendix A}.  If $G_\pm$ denote the two
one-sided gauge matrices relating the wave functions by
$\Psi=G\Psi_{\mathrm{KN}}$, the sewing matrices are related by
\begin{equation}
 D=G_+D_{\mathrm{KN}}G_-^{-1}.
 \label{eq:defect-gauge-relation}
\end{equation}

Set $E(t)=\ee^{\phi(0,t)}$.  The AKNS wave functions obey
\begin{equation}
 \Psi(0^+,t;k)=D(k,t)\Psi(0^-,t;k),
 \qquad
 D(k,t)=I+\frac{C(t)}{2ik},
 \label{eq:DA}
\end{equation}
with
\begin{equation}
 C(t)=\Lambda
 \begin{pmatrix}
 \rho_*(t)&-E(t)\\[2pt]
 \rho_*^2(t)/E(t)&-\rho_*(t)
 \end{pmatrix},
 \qquad C^2=0.
 \label{eq:C}
\end{equation}
Because this matrix is obtained by a gauge transformation of the compatible
Kaup--Newell defect, it satisfies
\begin{equation}
 D_t=M_+D-DM_- \,,
 \label{eq:AKNScompat}
\end{equation}
where $M_\pm = M(x = 0^\pm)$.
Thus the defect preserves the AKNS scattering spectrum in time
\cite{Caudrelier}.

Let $r=\rho(0,1)=\rho(0,0)$, where the second equality follows from annealed time
reversal.  Equations~\eqref{eq:initialphi} and \eqref{eq:triterminal} give
\begin{align}
 C(1)&=\Lambda
 \begin{pmatrix}r&-1\\ r^2&-r\end{pmatrix},
 \label{eq:C1}\\[1mm]
 C(0)&=\Lambda
 \begin{pmatrix}
 r&-r^2/\rho_0^2\\ \rho_0^2&-r
 \end{pmatrix}.
 \label{eq:C0}
\end{align}

\subsection{Reduction to a scalar Wiener--Hopf problem}

Define the half-line transforms of the terminal field,
\begin{equation}
 B_+(k)=\int_0^\infty \rho_x(x,1)\ee^{-2ikx}\dd x,
 \qquad
 B_-(k)=\int_{-\infty}^0 \rho_x(x,1)\ee^{-2ikx}\dd x.
 \label{eq:Bpm}
\end{equation}
Then $B_+$ is analytic for $\operatorname{Im}k<0$, $B_-$ is analytic for
$\operatorname{Im}k>0$, and mirror symmetry gives
\begin{equation}
 B_-(k)=-B_+(-k).
 \label{eq:Bsym}
\end{equation}

For fixed $t$, let $T_L^{(t)}(k)$ denote the reduced spatial transfer matrix  for the scattering problem \eqref{eq:AKNSL},
from $x=-\infty$ to $x=0^-$, and let $T_R^{(t)}(k)$ denote the reduced
transfer matrix from $x=0^+$ to $x=+\infty$.  ``Reduced'' means that the free
AKNS factors generated by the diagonal part of $L$ have been
removed.  The full left-to-right transfer matrix, including the defect, is
therefore
\begin{equation}
 T^{(t)}(k)=T_R^{(t)}(k)D(k,t)T_L^{(t)}(k).
 \label{eq:full-transfer-definition}
\end{equation}

At $t=1$ the half-line transfer matrices are
\begin{equation}
 T_R^{(1)}=\begin{pmatrix}1&0\\B_+&1\end{pmatrix},
 \qquad
 T_L^{(1)}=\begin{pmatrix}1&0\\B_-&1\end{pmatrix}.
 \label{eq:T1}
\end{equation}
Using Eq.~\eqref{eq:P0Q1} together with mirror symmetry, which makes
$\rho_x(x,1)$ odd in $x$, the corresponding matrices at $t=0$ are
\begin{equation}
 T_R^{(0)}=\begin{pmatrix}1&-B_-/\rho_0^2\\0&1\end{pmatrix},
 \qquad
 T_L^{(0)}=\begin{pmatrix}1&-B_+/\rho_0^2\\0&1\end{pmatrix}.
 \label{eq:T0}
\end{equation}
At $|x| \to \infty$, the matrix $M$ in \eqref{eq:AKNSM} simplifies to
\begin{equation}
M=\begin{pmatrix}2k^{2} & 0\\
0 & -2k^{2}
\end{pmatrix}.
\end{equation}
As a result, the temporal evolution of the transfer matrix, $\partial_{t}T=\left[M,T\right]$ yields
\begin{equation}
 T_{12}^{(1)}(k)=\ee^{4k^2}T_{12}^{(0)}(k).
 \label{eq:Ttime}
\end{equation}
Here and below, the two subscripts are the row and column indices, so
$T_{12}$ is the upper-right entry of the full matrix $T$.
Direct multiplication of Eqs.~\eqref{eq:C1}, \eqref{eq:C0},
\eqref{eq:T1}, and \eqref{eq:T0} gives
\begin{equation}
 T_{12}^{(1)}=-\frac{\Lambda}{2ik},
 \label{eq:T121}
\end{equation}
and
\begin{equation}
 \rho_0^2T_{12}^{(0)}=-(B_++B_-)
 +\frac{\Lambda}{2ik}
 \left(-r^2-rB_++rB_-+B_+B_-\right).
 \label{eq:T120}
\end{equation}
Combining Eqs.~\eqref{eq:Ttime}--\eqref{eq:T120}, one obtains the scalar
factorization
\begin{equation}
 \left[2ik-\Lambda r-\Lambda B_+(k)\right] \times
 \left[2ik+\Lambda r-\Lambda B_-(k)\right]
 =-4k^2-\rho_0^2\Lambda^2\ee^{-4k^2}.
 \label{eq:WH}
\end{equation}
The unknown endpoint density has disappeared from the right-hand side. Equation~\eqref{eq:WH} thus takes the form of a scalar Wiener--Hopf problem: the right-hand side is a known function on the real $k$ axis, and it is to be factorized into a product of two functions that are analytic in the lower and upper half-planes.

\subsection{Exact solution}

We denote the two factors on the left of Eq.~\eqref{eq:WH} by
\begin{equation}
 F_-(k)=2ik-\Lambda r-\Lambda B_+(k),\qquad
 F_+(k)=2ik+\Lambda r-\Lambda B_-(k).
 \label{eq:Fpm}
\end{equation}
$F_-$ is analytic for $\operatorname{Im}k<0$, $F_+$ is analytic for
$\operatorname{Im}k>0$, and Eq.~\eqref{eq:Bsym} gives $F_+(k)=-F_-(-k)$.  Both
sides of Eq.~\eqref{eq:WH} grow as $-4k^2$ at large $|k|$.  To obtain a
function suitable for factorization, we divide Eq.~\eqref{eq:WH} by
$\left(2ik-\alpha\right)\left(2ik+\alpha\right)=-\left(4k^{2}+\alpha^{2}\right)$, where $\alpha$ is a real
parameter.  Its value is tied to the zeros of $F_-$ and is fixed below.  This
gives
\begin{equation}
 \frac{F_-(k)}{2ik-\alpha}\,\frac{F_+(k)}{2ik+\alpha}
 =\mathcal{G}(k;\Lambda,\alpha),\qquad k\in\mathbb{R},
 \label{eq:WHnormalized}
\end{equation}
where
\begin{equation}
 \mathcal{G}(k;\Lambda,\alpha)=
 \frac{4k^2+\rho_0^2\Lambda^2\ee^{-4k^2}}
      {4k^2+\alpha^2}.
 \label{eq:G}
\end{equation}
On the real axis $\mathcal{G}$ is positive and tends to unity as
$|k|\to\infty$, so its image does not wind around the origin.  It therefore
has a unique zero-index factorization into two functions that are analytic and
zero-free in the lower and upper half-planes, respectively, and tend to unity
at infinity \cite{Noble}.  When the factor $2ik-\alpha$ carries the zero of
$F_-$ in the lower half-plane, if there is one, the two normalized factors on
the left of Eq.~\eqref{eq:WHnormalized} are precisely these functions.  Taking
the logarithm of Eq.~\eqref{eq:WHnormalized} and applying the
lower-half-plane Cauchy projection gives
\begin{equation}
 \frac{F_-(k)}{2ik-\alpha}=
 \exp\!\left[-\frac{1}{2\pi i}
 \int_{-\infty}^{\infty}
 \frac{\ln \mathcal{G}(q;\Lambda,\alpha)}{q-k}\dd q\right],
 \qquad \operatorname{Im}k<0.
 \label{eq:Cauchyfactor}
\end{equation}
The upper-half-plane factor follows from $F_+(k)=-F_-(-k)$ and gives nothing
new.  To extract $r$, we expand Eq.~\eqref{eq:Cauchyfactor} at large $|k|$.
With
\begin{equation}
 \mathcal{J}(\Lambda,\alpha)=
 \int_{-\infty}^{\infty}\ln\mathcal{G}(k;\Lambda,\alpha)\dd k
 =\int_{-\infty}^{\infty}
 \ln\!\left(
 \frac{4k^2+\rho_0^2\Lambda^2\ee^{-4k^2}}
      {4k^2+\alpha^2}
 \right)\dd k,
 \label{eq:J}
\end{equation}
the right-hand side of Eq.~\eqref{eq:Cauchyfactor} is
$1+\mathcal{J}/(2\pi ik)+O(k^{-2})$, and therefore
\begin{equation}
 F_-(k)=2ik-\alpha+\frac{\mathcal{J}(\Lambda,\alpha)}{\pi}
 +O(k^{-1}).
 \label{eq:Fasympt}
\end{equation}
On the other hand, $B_+(k)=O(k^{-1})$, so Eq.~\eqref{eq:Fpm} gives
$F_-(k)=2ik-\Lambda r+O(k^{-1})$.  Matching the constant terms yields
\begin{equation}
 r(\Lambda;\alpha)=
 \frac{\alpha-\mathcal{J}(\Lambda,\alpha)/\pi}{\Lambda}.
 \label{eq:rfromalpha}
\end{equation}

It remains to choose $\alpha$.  The right-hand side of Eq.~\eqref{eq:WH}, and
therefore $\mathcal J$, depends on $\Lambda$ only through $\Lambda^2$, so the
sign of $\Lambda$ enters the choice of $\alpha$ only through the left-hand
side.  The value at $k=0$ fixes it.  Since
$B_+(0)=\int_0^\infty\rho_x(x,1)\dd x=\rho_0-r$, Eq.~\eqref{eq:Fpm} gives
exactly $F_-(0)=-\rho_0\Lambda$.  On the other hand, $\mathcal{G}$ is even and
positive on the real axis, so the exponential in
Eq.~\eqref{eq:Cauchyfactor} tends to
$\sqrt{\mathcal{G}(0)}=\rho_0|\Lambda|/|\alpha|$ as $k\to0$ from below, and
Eq.~\eqref{eq:Cauchyfactor} gives
$F_-(0)=-\operatorname{sgn}(\alpha)\,\rho_0|\Lambda|$.  Therefore
\begin{equation}
 \operatorname{sgn}\alpha=\operatorname{sgn}\Lambda.
 \label{eq:alphasign}
\end{equation}
For $\alpha<0$ the factor $2ik-\alpha$ vanishes only in the upper
half-plane, and $F_-$ has no zeros in its half-plane of analyticity.  For
$\alpha>0$ it vanishes at $k=-i\alpha/2$, so $F_-$ has one zero there.

\subsubsection{Negative bias}

For $\Lambda<0$, Eq.~\eqref{eq:alphasign} requires $\alpha<0$, and $F_-$ is
zero-free for $\operatorname{Im}k<0$.  For $0<|\Lambda|\leq\Lambda_c$ the
right-hand side of Eq.~\eqref{eq:WH} does vanish on the imaginary axis, at
the same points as for $\Lambda>0$ [see Eq.~\eqref{eq:alphaeq} below], but
these zeros belong to the analytic continuations of the two factors, not to
$F_-$ in its own half-plane.  Any $\alpha<0$ gives the same $r$: the identity
\begin{equation}
 \int_{-\infty}^{\infty}\ln\frac{4k^{2}+a^{2}}{4k^{2}+b^{2}}\,\dd k
 =\pi\left(|a|-|b|\right),
 \label{eq:logidentity}
\end{equation}
valid for real nonzero $a$ and $b$, shows that
$\alpha-\mathcal J(\Lambda,\alpha)/\pi$ does not depend on $\alpha$ for
$\alpha<0$.  For later convenience we choose
\begin{equation}
 \alpha=\rho_0\Lambda<0.
 \label{eq:alphanegchoice}
\end{equation}
This choice is valid for every $\Lambda<0$, and it leads to the explicit
expansions of $\mathcal{J}$ used in Sec.~\ref{sec:asymptotics}.  Another
choice, which makes the analyticity of the solution at $\Lambda=0$ manifest,
is discussed there.  Equation~\eqref{eq:rfromalpha} then becomes
\begin{equation}
 r(\Lambda)=\rho_0-
 \frac{\mathcal{J}(\Lambda,\rho_0\Lambda)}{\pi\Lambda}.
 \label{eq:rnegative}
\end{equation}
This branch exists for all $\Lambda<0$.  Its $\mu$, $R$, and $S$ follow from
Eqs.~\eqref{eq:mufromr} and \eqref{eq:RSfromr}; it covers $0<R<\rho_0$ and
realizes the finite Legendre--Fenchel transform
\eqref{eq:Legendre-Fenchel}.

\subsubsection{Positive bias}

For $\Lambda>0$, Eq.~\eqref{eq:alphasign} requires $\alpha>0$, and $F_-$
vanishes at $k=-i\alpha/2$.  The source is spatially localized and acts for a
finite time.  Far from the origin the MFT equations can therefore be
linearized about $\rho=\rho_0$ and $p=0$, where they reduce to diffusion
equations.  Consequently, $\rho_x(x,1)$ has Gaussian tails, and the integrals
\eqref{eq:Bpm} converge for every complex $k$.  Hence $B_\pm$ are entire
functions.  Since Eq.~\eqref{eq:WH} holds on the real axis, analytic
continuation extends it to the whole complex $k$ plane.  Its left-hand side
vanishes at $k=-i\alpha/2$, and so must its right-hand side.  Setting
$2ik=\alpha$ gives
\begin{equation}
 \alpha^2\ee^{-\alpha^2}=\rho_0^2\Lambda^2.
 \label{eq:alphaeq}
\end{equation}
Real positive roots exist only for
\begin{equation}
 0<\Lambda\leq\Lambda_c,
 \qquad
 \Lambda_c=\frac{1}{\rho_0\sqrt{e}}.
 \label{eq:lambdac}
\end{equation}
There are two roots,
\begin{equation}
 \alpha_0(\Lambda)=\sqrt{-W_0(-\rho_0^2\Lambda^2)},
 \qquad 0<\alpha_0\leq1,
 \label{eq:alpha0}
\end{equation}
and
\begin{equation}
 \alpha_1(\Lambda)=\sqrt{-W_{-1}(-\rho_0^2\Lambda^2)},
 \qquad 1\leq\alpha_1<\infty.
 \label{eq:alpha1}
\end{equation}
Here $W_0$ and $W_{-1}$ are the two real branches of the Lambert $W$ function,
defined by $W(z)\,\ee^{W(z)}=z$ \cite{DLMF}.  For $-1/\ee\leq z<0$,
$W_0(z)\in[-1,0)$ and $W_{-1}(z)\leq-1$, and the two branches meet at
$z=-1/\ee$, that is, at $\Lambda=\Lambda_c$.
For either root, $r$ is obtained as a function of $\Lambda$ through Eq.~\eqref{eq:rfromalpha}.

The root $\alpha_0$ gives the branch continuously connected to the typical
state.  Its saddle-point value is
\begin{equation}
 \mu_0(\Lambda)=\frac{2}{\Lambda}
 \int_0^\Lambda
 \left[\alpha_0(\lambda)
 -\frac{\mathcal{J}(\lambda,\alpha_0(\lambda))}{\pi}\right]\dd\lambda.
 \label{eq:mu0}
\end{equation}
Equations~\eqref{eq:rfromalpha}, \eqref{eq:mu0}, and
\eqref{eq:RSfromr} determine $R$ and $S$ exactly by quadratures.

The root $\alpha_1$ gives the second symmetric branch.  The integration
constant in Eq.~\eqref{eq:muode} is fixed by matching the two branches where
$\alpha_0=\alpha_1=1$:
\begin{equation}
 \Lambda\mu_1(\Lambda)=
 \Lambda_c\mu_0(\Lambda_c)
 +2\int_{\Lambda_c}^{\Lambda}
 \left[\alpha_1(\lambda)
 -\frac{\mathcal{J}(\lambda,\alpha_1(\lambda))}{\pi}\right]\dd\lambda.
 \label{eq:mu1}
\end{equation}
We now simplify this result further.  For $\lambda>0$
both $\alpha_0$ and $\alpha_1$ are positive, and Eq.~\eqref{eq:logidentity}
gives
\begin{equation}
 \mathcal{J}(\lambda,\alpha_1)=\mathcal{J}(\lambda,\alpha_0)
 +\pi(\alpha_0-\alpha_1).
 \label{eq:J01}
\end{equation}
Using this relation in Eq.~\eqref{eq:mu0} at $\Lambda=\Lambda_c$, we obtain
\begin{equation}
 \Lambda_c\mu_0(\Lambda_c)=C
 +2\int_0^{\Lambda_c}\left[\alpha_1(\lambda)
 -\frac{\mathcal{J}(\lambda,\alpha_1(\lambda))}{\pi}\right]\dd\lambda,
 \label{eq:mu0c}
\end{equation}
where
\begin{equation}
 C=4\int_0^{\Lambda_c}\left[\alpha_0(\lambda)-\alpha_1(\lambda)\right]\dd\lambda.
 \label{eq:Cdef}
\end{equation}
The integral in Eq.~\eqref{eq:mu0c} combines with the integral in
Eq.~\eqref{eq:mu1}, which now starts from $\lambda=0$.  To evaluate $C$, we
change the integration variable from $\lambda$ to $\alpha$.  By
Eq.~\eqref{eq:alphaeq}, both roots are described by the single
parametrization
\begin{equation}
 \lambda(\alpha)=\frac{\alpha\,\ee^{-\alpha^2/2}}{\rho_0}.
 \label{eq:lambdaofalpha}
\end{equation}
As $\alpha$ increases from $0$ to $1$, $\lambda$ increases from $0$ to
$\Lambda_c$, and this part of the curve is the root $\alpha_0(\lambda)$.  As
$\alpha$ increases further from $1$ to $\infty$, $\lambda$ decreases back to
$0$, and this part is the root $\alpha_1(\lambda)$.  Therefore
\begin{equation}
 C=4\int_0^1\alpha\,\frac{\dd\lambda}{\dd\alpha}\,\dd\alpha
 +4\int_1^\infty\alpha\,\frac{\dd\lambda}{\dd\alpha}\,\dd\alpha
 =-4\int_0^\infty\lambda(\alpha)\,\dd\alpha=-\frac{4}{\rho_0},
 \label{eq:Cvalue}
\end{equation}
where we integrated by parts; the boundary terms vanish because
$\alpha\lambda(\alpha)\to0$ at $\alpha=0$ and as $\alpha\to\infty$.  As a
result, Eq.~\eqref{eq:mu1} takes the form
\begin{equation}
 \Lambda\mu_1(\Lambda)=-\frac{4}{\rho_0}
 +2\int_0^{\Lambda}\left[\alpha_1(\lambda)
 -\frac{\mathcal{J}(\lambda,\alpha_1(\lambda))}{\pi}\right]\dd\lambda.
 \label{eq:mu1-exact}
\end{equation}
Again, Eqs.~\eqref{eq:rfromalpha} and \eqref{eq:RSfromr} give $R$ and $S$.
As $\Lambda$ increases from zero to $\Lambda_c$, the first branch runs from
$R=\rho_0$ to a fold value $R_c$.  The second branch is traversed in the opposite
direction: as $\Lambda$ decreases from $\Lambda_c$ to zero, $R$ increases
from $R_c$ to infinity.  Thus $S(R)$ is single-valued along this continuation,
but there are two finite saddle-point values at the same positive
$\Lambda$.

For $\Lambda>\Lambda_c$, Eq.~\eqref{eq:alphaeq} has no real positive root,
and the one-zero real symmetric factorization above supplies no
solution.

\begin{figure}[!tbp]
 \centering
 \includegraphics[width=0.9\linewidth]{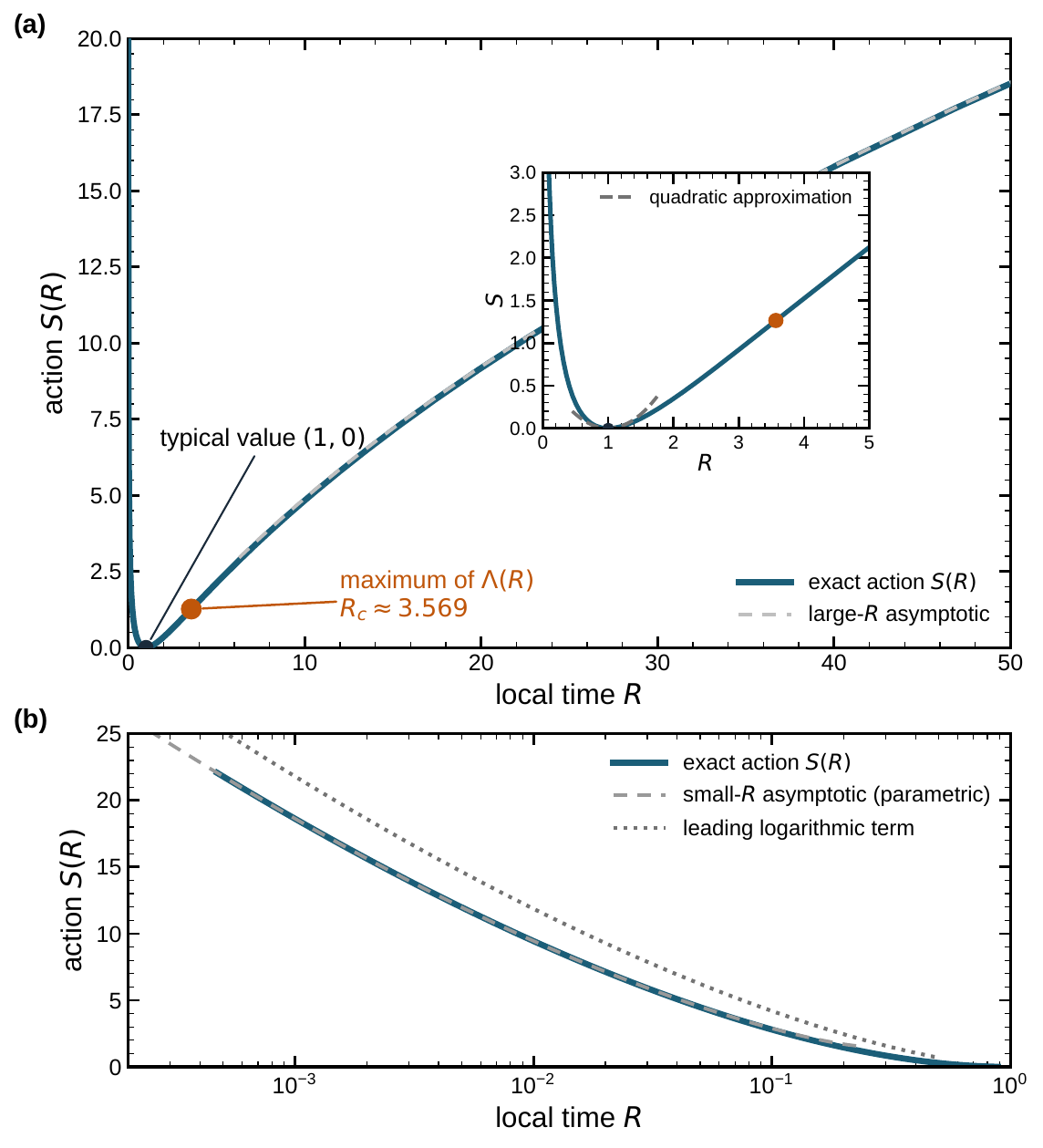}
 \caption{Action on the optimal path for the annealed KMP local-time
 problem at $\rho_0=1$ (solid curves).  (a) $S(R)$ for $0<R\le50$.  The
 minimum is at the typical value $R=1$.  The marked point is the maximum of
 $\Lambda(R)=\dd S/\dd R$, where the two positive-$\Lambda$ branches meet;
 beyond it $\Lambda$ decreases and $S(R)$ is concave.  The dashed curve is the
 large-$R$ asymptotic \eqref{eq:larger-next}, drawn parametrically in
 $\Lambda$.  The inset shows $0<R\le5$ and compares the exact curve with the
 quadratic asymptotic $S\simeq(3\sqrt{\pi}/8)(R-1)^2$ (dashed).  (b) The small-$R$
 tail on a logarithmic $R$ axis.  The dashed curve is the corrected
 parametric asymptotic \eqref{eq:small-R-parametric-corrected}, and the dotted
 curve is the leading-logarithm asymptotic \eqref{eq:small-R-action}.}
 \label{fig:action}
\end{figure}

\begin{figure}[!tbp]
 \centering
 \includegraphics[width=0.97\linewidth]{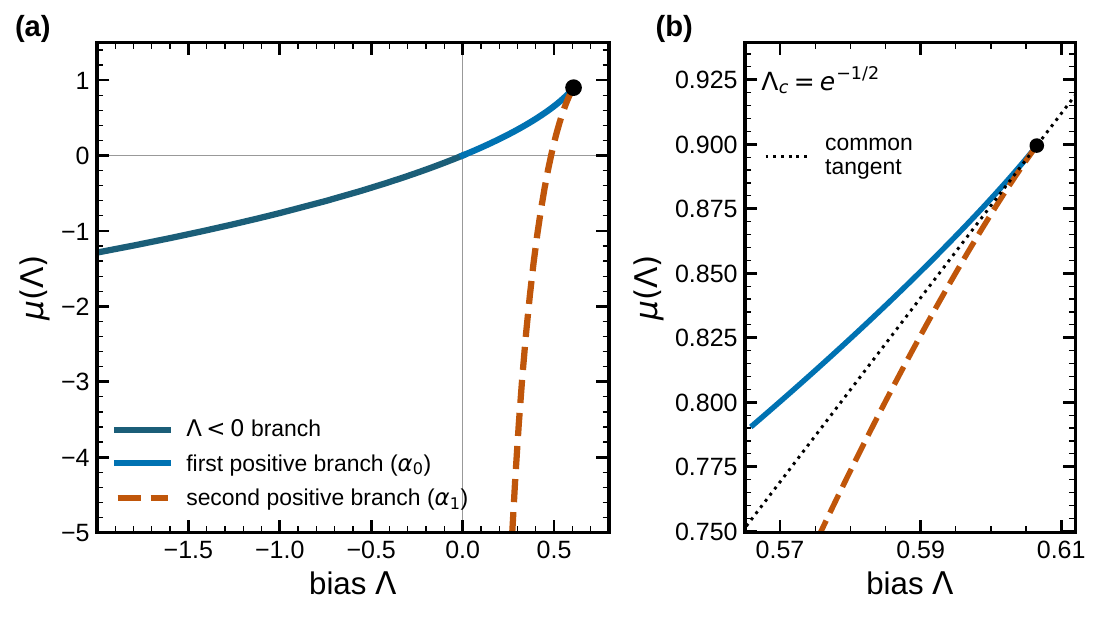}
 \caption{Saddle-point value $\mu(\Lambda)$ of the tilted functional for
 $\rho_0=1$.  (a) The negative branch \eqref{eq:rnegative} and the positive
 branch with $\alpha=\alpha_0$ join analytically at $\Lambda=0$, where
 $\mu=0$.  At $\Lambda_c=\ee^{-1/2}$ (marked point) this branch meets the
 second positive branch, $\alpha=\alpha_1$.  On the second branch
 $\Lambda\mu\to-4$ as $\Lambda\to0^+$ [Eq.~\eqref{eq:mu1-exact}], so $\mu$
 diverges.  (b) Close-up of the fold.  The two positive branches have a
 common tangent (dotted line) of slope $R_c$, because $R=\dd\mu/\dd\Lambda$ is
 continuous there.  Their curvature $\dd R/\dd\Lambda$, however, diverges at
 the fold, since $\mu-\mu(\Lambda_c)-R_c(\Lambda-\Lambda_c)\propto
 \pm(\Lambda_c-\Lambda)^{3/2}$, with the upper sign on the first positive
 branch and the lower sign on the second.  This is why the junction
 looks sharp on the scale of panel (a).}
 \label{fig:mu}
\end{figure}

For $\rho_0=1$ the two positive branches meet at
\begin{equation}
 \begin{gathered}
 \Lambda_c=\ee^{-1/2}=0.606530660\ldots,
 \qquad
 R_c=3.568709115\ldots,\\
 S(R_c)=1.265041073\ldots.
 \end{gathered}
 \label{eq:numericalfold}
\end{equation}
The resulting action for $\rho_0=1$, obtained by numerical evaluation of the
integrals in the exact formulas, is shown in Fig.~\ref{fig:action}, and the
corresponding saddle-point value $\mu(\Lambda)=\Lambda R-S(R)$, which is
double-valued for $0<\Lambda<\Lambda_c$, in Fig.~\ref{fig:mu}.  The plot of
$\mu(\Lambda)$ shows the three branches and the fold directly: for
$0<\Lambda<\Lambda_c$ there are two saddle-point values, which merge at
$\Lambda_c$, whereas $S(R)$ in Fig.~\ref{fig:action} is a single curve whose
slope $\Lambda=\dd S/\dd R$ reaches its maximum $\Lambda_c$ at $R=R_c$.

\subsubsection{Asymptotic behaviors}
\label{sec:asymptotics}

We first derive the small-bias expansion from the simpler negative branch.
The logarithm in Eq.~\eqref{eq:J} can be written as
\begin{equation}
 \mathcal{J}(\Lambda,\rho_0\Lambda)
 =\int_{-\infty}^{\infty}
 \ln\!\left[
 1+\frac{\rho_0^2\Lambda^2(\ee^{-4k^2}-1)}
          {4k^2+\rho_0^2\Lambda^2}
 \right]\dd k.
 \label{eq:J-small-start}
\end{equation}
The quantity added to one is uniformly $O(\Lambda^2)$: the apparent
singularity at $k=0$ is removed by
$\ee^{-4k^2}-1=-4k^2+O(k^4)$.  Expanding the logarithm therefore gives
\begin{equation}
 \mathcal{J}(\Lambda,\rho_0\Lambda)
 =\rho_0^2\Lambda^2\int_{-\infty}^{\infty}
 \frac{\ee^{-4k^2}-1}{4k^2+\rho_0^2\Lambda^2}\dd k
 +O(\Lambda^4).
 \label{eq:J-small-expanded}
\end{equation}
In the remaining integral, setting $\Lambda=0$ gives $-\sqrt{\pi}$.  The
first correction comes from $k=O(|\rho_0\Lambda|)$; replacing
$\ee^{-4k^2}-1$ there by $-4k^2$ yields
\begin{equation}
 \int_{-\infty}^{\infty}
 \frac{\ee^{-4k^2}-1}{4k^2+\rho_0^2\Lambda^2}\dd k
 =-\sqrt{\pi}+\frac{\pi}{2}|\rho_0\Lambda|+O(\Lambda^2).
 \label{eq:J-small-integral}
\end{equation}
Hence
\begin{equation}
 \mathcal{J}(\Lambda,\rho_0\Lambda)
 =-\sqrt{\pi}\,\rho_0^2\Lambda^2
 +\frac{\pi}{2}|\rho_0\Lambda|^3+O(\Lambda^4).
 \label{eq:J-small}
\end{equation}
For the positive branch connected to equilibrium,
\begin{equation}
 \alpha_0=\rho_0\Lambda+\frac{\rho_0^3\Lambda^3}{2}+O(\Lambda^5),
 \qquad
 \mathcal{J}(\Lambda,\alpha_0)
 =\mathcal{J}(\Lambda,\rho_0\Lambda)
 +\pi(\rho_0\Lambda-\alpha_0),
 \label{eq:positive-small-identities}
\end{equation}
where the second equality follows from Eq.~\eqref{eq:logidentity}.  Equations~\eqref{eq:rnegative} and
\eqref{eq:rfromalpha} with \eqref{eq:alpha0} therefore give the same analytic expansion from the two
sides of $\Lambda=0$:
\begin{align}
 r(\Lambda)&=\rho_0+\frac{\rho_0^2}{\sqrt{\pi}}\Lambda
 +\frac{\rho_0^3}{2}\Lambda^2+O(\Lambda^3),
 \label{eq:rsmall}\\
 \mu(\Lambda)&=\rho_0\Lambda+
 \frac{2\rho_0^2}{3\sqrt{\pi}}\Lambda^2
 +\frac{\rho_0^3}{4}\Lambda^3+O(\Lambda^4),
 \label{eq:musmall}\\
 R(\Lambda)&=\rho_0+
 \frac{4\rho_0^2}{3\sqrt{\pi}}\Lambda
 +\frac{3\rho_0^3}{4}\Lambda^2+O(\Lambda^3),
 \label{eq:Rsmall}\\
 S(R)&=\frac{3\sqrt{\pi}}{8\rho_0^2}(R-\rho_0)^2
 -\frac{27\pi^{3/2}}{256\rho_0^3}(R-\rho_0)^3
 +O\!\left((R-\rho_0)^4\right).
 \label{eq:Ssmall}
\end{align}
The $|\Lambda|^3$ term in Eq.~\eqref{eq:J-small} cancels from $r$, and this
is not accidental: $r(\Lambda)$ is analytic at $\Lambda=0$.  To see this, we
use the freedom in the choice of $\alpha$ for $\Lambda<0$ and take, for
$|\Lambda|\le\Lambda_c$, the odd continuation of $\alpha_0$,
\begin{equation}
 \tilde\alpha(\Lambda)=\operatorname{sgn}(\Lambda)
 \sqrt{-W_0(-\rho_0^2\Lambda^2)}
 =\rho_0\Lambda+\frac{\rho_0^3\Lambda^3}{2}+O(\Lambda^5).
 \label{eq:alphatilde}
\end{equation}
It coincides with $\alpha_0$ for $\Lambda>0$ and is negative for $\Lambda<0$,
as Eq.~\eqref{eq:alphasign} requires.  Since $\tilde\alpha^2$ satisfies
Eq.~\eqref{eq:alphaeq}, the numerator of $\mathcal{G}$ in Eq.~\eqref{eq:G}
vanishes at $4k^2=-\tilde\alpha^2$, together with the denominator.  As a
result,
\begin{equation}
 \mathcal{G}(k;\Lambda,\tilde\alpha)-1
 =\frac{\rho_0^2\Lambda^2\ee^{-4k^2}-\tilde\alpha^2}{4k^2+\tilde\alpha^2}
\end{equation}
is an analytic function of $\rho_0^2\Lambda^2$ near zero, uniformly
$O(\Lambda^2)$ for real $k$, and it decays as $k^{-2}$ at large $|k|$.
Therefore $\mathcal{J}(\Lambda,\tilde\alpha)$ is an analytic function of
$\Lambda^2$, and Eq.~\eqref{eq:rfromalpha} shows that
$r=[\tilde\alpha-\mathcal{J}(\Lambda,\tilde\alpha)/\pi]/\Lambda$ is analytic
at $\Lambda=0$.  Hence $\mu(\Lambda)$, $R(\Lambda)$, and $S(R)$ are analytic
across $\Lambda=0$, that is, across the typical value $R=\rho_0$: the
expansions \eqref{eq:rsmall}--\eqref{eq:Ssmall} extend to all orders, and
there is no dynamical phase transition at $R=\rho_0$.

It follows from Eq.~\eqref{eq:musmall} that, in particular,
\begin{equation}
 \mu''(0)=\frac{4\rho_0^2}{3\sqrt{\pi}},
 \qquad
 \mu'''(0)=\frac{3\rho_0^3}{2}.
 \label{eq:cumulants}
\end{equation}
These are derivatives of the saddle-point value $\mu(\Lambda)$ rather than of
a finite SCGF [see Eq.~\eqref{eq:SCGFdiverges} below].  The variance of typical fluctuations is fixed by the curvature
of the action at its minimum, $1/S''(\rho_0)=\mu''(0)$, and agrees exactly
with the general annealed result of  Ref.~\cite{SmithMeerson2024},
\begin{equation}
 \mu''(0)=\frac{2\sigma(\rho_0)}{3\sqrt{\pi}D(\rho_0)^{3/2}},
\end{equation}
after substituting $D(\rho_0)=1$ and $\sigma(\rho_0)=2\rho_0^2$.  In the original
variables,
\begin{equation}
 \operatorname{Var}R_T\simeq
 \frac{4\rho_0^2}{3\sqrt{\pi T}}.
 \label{eq:physicalvariance}
\end{equation}

On the second positive branch, $\Lambda\to0^+$ corresponds to $R\to\infty$.
Its asymptotics follow from the exact
formulas.  By Eq.~\eqref{eq:J01}, on this branch Eq.~\eqref{eq:rfromalpha}
becomes $\Lambda r=2\alpha_1-\alpha_0-\mathcal{J}(\Lambda,\alpha_0)/\pi$, and the
integrand in Eq.~\eqref{eq:mu1-exact} becomes
$2\alpha_1-\alpha_0-\mathcal{J}(\lambda,\alpha_0)/\pi$.  As $\Lambda\to0^+$,
$\alpha_1\to\infty$, whereas $\alpha_0=\rho_0\Lambda+O(\Lambda^3)$ and
$\mathcal{J}(\Lambda,\alpha_0)=O(\Lambda^2)$.  The parametrization
\eqref{eq:lambdaofalpha} gives exactly
$\int_0^\Lambda\alpha_1\dd\lambda=\Lambda(\alpha_1+\alpha_1^{-1})$.
Hence $\Lambda r=2\alpha_1-\rho_0\Lambda+O(\Lambda^2)$ and
\begin{equation}
 \Lambda\mu_1=-\frac{4}{\rho_0}
 +4\Lambda\left(\alpha_1+\frac{1}{\alpha_1}\right)
 -\rho_0\Lambda^2+O(\Lambda^3).
 \label{eq:mu1-expansion}
\end{equation}
Equation~\eqref{eq:RSfromr} then yields
\begin{equation}
 R\simeq\frac{4}{\rho_0\Lambda^2}-\frac{4}{\Lambda\alpha_1}-\rho_0,
 \qquad
 S\simeq\frac{8}{\rho_0\Lambda}-4\alpha_1-\frac{8}{\alpha_1},
 \label{eq:larger-next}
\end{equation}
with $\alpha_1(\Lambda)$ from Eq.~\eqref{eq:alpha1}.  We have kept
$\alpha_1$ unexpanded deliberately.  It is an explicit function of
$\Lambda$, whereas its own small-$\Lambda$ expansion,
$\alpha_1^2=\ln[1/(\rho_0^2\Lambda^2)]+\ln\ln[1/(\rho_0^2\Lambda^2)]+\dots$,
converges only logarithmically.  Expanding it would spoil the accuracy of
Eqs.~\eqref{eq:larger-next}, which already agree well with the exact curve at
moderate $R$ (Fig.~\ref{fig:action}).  The leading terms are
\begin{equation}
 R\simeq\frac{4}{\rho_0\Lambda^2},
 \qquad
 S\simeq\frac{8}{\rho_0\Lambda},
 \qquad
 S(R)\simeq4\sqrt{\frac{R}{\rho_0}}.
 \label{eq:larger}
\end{equation}
Because this tail is sublinear, the Legendre--Fenchel transform
\eqref{eq:Legendre-Fenchel} is infinite for every $\Lambda>0$:
\begin{equation}
 \sup_R[\Lambda R-S(R)]=\infty
 \qquad (\Lambda>0).
 \label{eq:SCGFdiverges}
\end{equation}
The two finite positive-$\Lambda$ branches are therefore local extrema (a
maximum on the first branch, a minimum on the second) of $\Lambda R-S(R)$,
not global canonical
optima and not finite values of the SCGF.  By contrast, the negative branch
gives the finite Legendre--Fenchel transform for $\Lambda<0$.

For $R\ll1$, the negative-bias factorization gives a useful explicit
asymptotic.  Here we set $\rho_0=1$; the general case follows from
Eq.~\eqref{eq:KMPscalingS}.
Put $\xi=-\Lambda\gg1$ and let $b^2=W_0(\xi^2)$, so that $b^2+\ln b^2=2\ln\xi$.  Splitting the
integral in Eq.~\eqref{eq:J} into its elementary part and a localized
remainder gives
\begin{equation}
 \mathcal J(-\xi,-\xi)=-\pi\xi+
 \int_0^\infty
 \ln\!\left(1+\frac{\xi^2\ee^{-q^2}}{q^2}\right)\dd q
 =-\pi\xi+\frac{2}{3}b^3+o(b^3).
 \label{eq:small-R-J}
\end{equation}
Using Eqs.~\eqref{eq:rnegative}, \eqref{eq:mufromr}, and
\eqref{eq:RSfromr}, one obtains
\begin{equation}
 R\simeq\frac{4b}{\pi\xi},\qquad
 S\simeq\frac{4b^3}{3\pi}.
 \label{eq:small-R-parametric}
\end{equation}
Since $b^2=W_0(\xi^2)\simeq2\ln\xi$, this yields, to leading logarithmic
accuracy,
\begin{equation}
 S(R)\simeq\frac{8\sqrt2}{3\pi}
 \left[\ln\!\left(\frac{1}{R}\right)\right]^{3/2},
 \qquad R\to0,
 \label{eq:small-R-action}
\end{equation}
and
\begin{equation}
 \Lambda(R)\simeq-
 \frac{4\sqrt2}{\pi R}
 \sqrt{\ln\!\left(\frac{1}{R}\right)}.
 \label{eq:small-R-lambda}
\end{equation}
In particular, the action diverges at $R=0$.  This divergence has a simple
origin in the KMP model.  In equilibrium the energy of a single site is
exponentially distributed, so the probability that it is smaller than
$\epsilon$ is only of order $\epsilon/\rho_0$, and keeping the energy near
the origin anomalously small carries a cost that grows logarithmically.  In
the MFT this appears through the term $-\ln[\rho(x,0)/\rho_0]$ in the
initial cost \eqref{eq:initialcost}, which diverges as $\rho\to0$.  For the
SSEP, by contrast, an empty site has the finite equilibrium probability
$1-\rho_0$, and the local-time rate function is finite at $R=0$
\cite{MeersonSmithSSEP}.  The same $[\ln(1/R)]^{3/2}$ form of the small tail
appears in other KMP problems in which energy is prevented from reaching, or
from leaving, a small region \cite{BM2024interval,KMPmoments}.  The
relation between these tails is discussed in
\hyperref[app:SmallTails]{Appendix B}.

Equations~\eqref{eq:small-R-action} and \eqref{eq:small-R-lambda} keep only
the leading power of $\ln(1/R)$, and they converge slowly.  The parametric form is considerably more accurate once its
first corrections are kept.  The transition region of the integrand in
Eq.~\eqref{eq:small-R-J} near $q=b$ has width of order $1/b$.  A boundary-layer
expansion around this region gives
\begin{equation}
 \int_0^\infty
 \ln\!\left(1+\frac{\xi^2\ee^{-q^2}}{q^2}\right)\dd q
 =\frac{2b^3}{3}+2b+\frac{\pi^2}{12b}+O(b^{-3}).
 \label{eq:small-R-integral-corrected}
\end{equation}
Using this expansion in the remaining steps of the calculation gives
\begin{equation}
 R\simeq\frac{4}{\pi\xi}\left(b-\frac1b\right),\qquad
 S\simeq\frac{1}{\pi}\left[\frac{4b^3}{3}-4b
 +\left(8+\frac{\pi^2}{6}\right)\frac1b\right],
 \label{eq:small-R-parametric-corrected}
\end{equation}
where the neglected terms are smaller by further powers of $1/b$.

\section{Asymptotics and numerical tests}
\label{sec:results}

\subsection{Scaling origin of the large-\texorpdfstring{$R$}{R} tail}

There is a simple physical argument for the square-root asymptotic in
Eq.~\eqref{eq:larger}.  We set $\rho_0=1$ in this argument.  At $R\gg1$ the
optimal history develops a high and narrow energy peak around the origin.
Let its characteristic width be $w$.  During the main part of the history
its height is of order $R$, because
$R=\int_0^1\rho(0,t)\dd t$.  The excess energy carried by the peak is therefore
of order
\begin{equation}
 M\sim Rw.
 \label{eq:larger-mass}
\end{equation}
The $\rho$ equation is a conservation law, so this excess energy must be supplied
by the annealed initial profile.  For $\rho\gg1$ the integrand in
Eq.~\eqref{eq:initialcost} is asymptotic to $\rho$.  Consequently,
\begin{equation}
 S_{\mathrm{in}}\sim Rw.
 \label{eq:larger-initial-scaling}
\end{equation}

Within the narrow peak, the two large contributions to the energy current
are of the same order of magnitude,
\begin{equation}
 \rho_x\sim\rho^2v.
 \label{eq:larger-current-balance}
\end{equation}
Since $\rho_x\sim R/w$, this gives
\begin{equation}
 v\sim\frac{1}{Rw}.
 \label{eq:larger-v-scaling}
\end{equation}
The corresponding dynamical action scales as
\begin{equation}
 S_{\mathrm{dyn}}
 \sim \int_0^1\!\dd t\int_{\text{peak}}\!\dd x\,\rho^2v^2
 \sim R^2\frac{1}{R^2w^2}\,w
 \sim\frac{1}{w}.
 \label{eq:larger-dynamic-scaling}
\end{equation}
Thus, up to numerical coefficients,
\begin{equation}
 S(R,w)\sim Rw+\frac{1}{w}.
 \label{eq:larger-variational-scaling}
\end{equation}
Minimization over $w$ yields
\begin{equation}
 w\sim R^{-1/2},\qquad S(R)\sim\sqrt{R},\qquad
 \Lambda=\frac{\dd S}{\dd R}\sim R^{-1/2}.
 \label{eq:larger-scaling-summary}
\end{equation}
This scaling argument does not determine the numerical coefficient.  The
exact solution gives $S\simeq4\sqrt{R}$ and
$\Lambda\simeq2/\sqrt{R}$ for $\rho_0=1$.

\subsection{Numerical solution at prescribed local time}
\label{sec:numerics}

We also solved the mirror-symmetric MFT boundary-value problem directly at
prescribed $R$, using a fixed-$R$ Newton--Krylov implementation of the
Chernykh--Stepanov back-and-forth iteration algorithm
\cite{ChernykhStepanov}.  The calculation imposed the exact jump condition at
the origin rather than replacing the singular source by a narrow Gaussian.
Details of the numerical implementations are given in
\hyperref[app:Numerics]{Appendix C}.

\begin{figure}[!tbp]
 \centering
 \includegraphics[width=\linewidth]{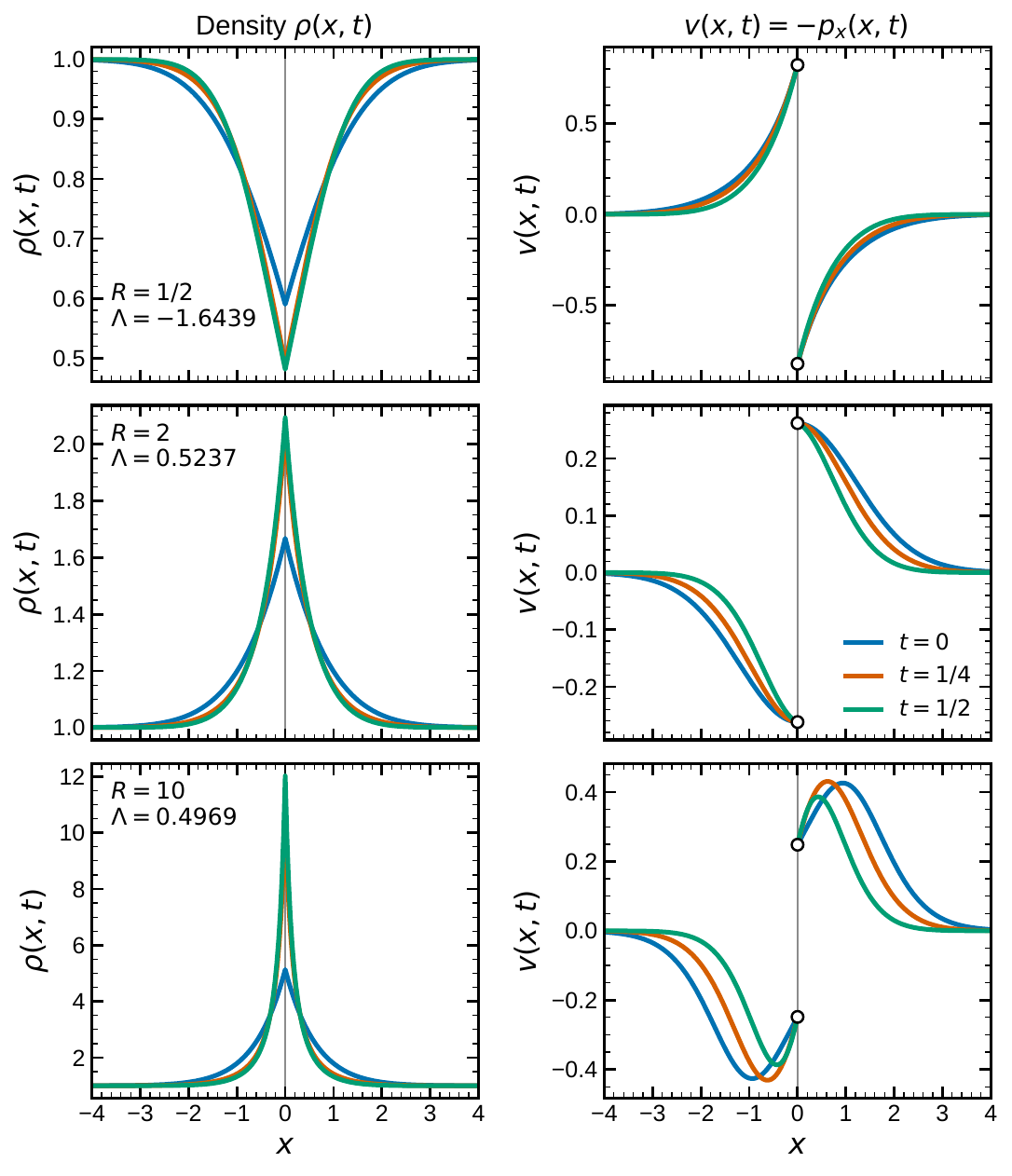}
 \caption{Numerical mirror-symmetric optimal paths for $\rho_0=1$ at
 $R=1/2$ (negative-$\Lambda$ branch), $R=2$ (equilibrium-connected positive
 branch), and $R=10$ (second positive branch).  Shown are $\rho(x,t)$ (left) and
 $v(x,t)=-p_x(x,t)$ (right) at $t=0$, $1/4$, and $1/2$.  Later times follow
 from the annealed time-reversal symmetry.  The open circles show the
 one-sided values $v(0^\pm,t)=\pm\Lambda/2$; the jump at the origin is not
 numerically smoothed.}
 \label{fig:optimal-profiles}
\end{figure}

Ordinary fixed-$\Lambda$ iteration follows the equilibrium-connected branch
but does not reliably reach the large-$R$ continuation, on which $\Lambda R-S(R)$ has a local minimum
rather than a maximum at fixed $\Lambda$.  Prescribing $R$ instead allowed us to continue onto this branch.
Figure~\ref{fig:optimal-profiles} shows optimal paths at three values of $R$,
one on each branch: $R=1/2$ on the negative-$\Lambda$ branch, $R=2$ on the
equilibrium-connected positive branch, and $R=10$ on the second positive
branch, beyond the fold.  At $R=1/2$ the energy is depleted near the origin;
at $R=2$ and $10$ a peak forms there, and it becomes high and narrow as $R$
grows.  The computed values of the Lagrange multiplier are
$\Lambda=-1.643894$, $0.523746$, and $0.496861$ for $R=1/2$, $2$, and $10$,
respectively.  The exact values from Eqs.~\eqref{eq:rnegative} and
\eqref{eq:alpha0}--\eqref{eq:mu1} are $-1.643871$, $0.523744$, and
$0.496864$, so the relative deviation is at most $1.4\times10^{-5}$.  The
action evaluated on the numerical histories, $S=0.295699$, $0.347585$, and
$4.83237$, agrees with the exact values $0.295697$, $0.347582$, and $4.83235$
with a relative deviation below $1\times10^{-5}$.  The
numerical histories are also time symmetric,
$\rho(x,t)=\rho(x,1-t)$, to within $8\times10^{-4}$ of the peak density,
although this symmetry was not imposed.

\subsection{Tests of reflection symmetry}
\label{sec:reflection-tests}

The exact solution above assumes mirror symmetry of the optimal path.  For the
SSEP this symmetry can be proved: the annealed MFT action is jointly convex in
the density and the current, so symmetrizing an asymmetric history does not
increase its action \cite{MeersonSmithSSEP}.  The KMP problem lacks this
property.  With $y=j+\rho_x$, its dynamical Lagrangian $y^2/(4\rho^2)$ is not
jointly convex in $(\rho,y)$, as the determinant of its Hessian,
$-y^2/(4\rho^6)$, is negative; consistently, the rate function itself becomes
concave beyond $R_c$ (Fig.~\ref{fig:action}).  We therefore tested the
symmetry numerically.

We solved the fixed-$R$ problem for $\rho_0=1$ on the full line, with no
relation imposed between the fields at $x$ and $-x$, and perturbed the initial
Newton iterate by odd fields [Eq.~\eqref{eq:odd-seed}].  Over
$0.015\leq R\leq30$, more than three decades of the local time, and for seed
amplitudes up to $|\varepsilon|=0.5$, all converged runs returned the
mirror-symmetric solution, with $\Lambda$ in agreement with the exact values.
Two especially demanding calculations did not converge, but neither produced
an asymmetric solution (\hyperref[app:NumFull]{Appendix C.2}).  These tests
give strong support to the mirror symmetry assumed in the exact solution.

\section{Summary and discussion}
\label{sec:summary}

We have studied the full statistics of the local time at a point in
one-dimensional diffusive lattice gases, for the annealed (equilibrium)
initial condition, in the framework of the MFT.  For an arbitrary lattice gas
in equilibrium, characterized by the transport coefficients $D(\rho)$ and
$\sigma(\rho)$, we derived two exact relations: the virial identity
\eqref{eq:virial}, which expresses the saddle-point value $\mu(\Lambda)$
through the endpoint density $r(\Lambda)$, and the annealed time-reversal
relation \eqref{eq:timereversal-general}.  They generalize relations found
for the SSEP in Ref.~\cite{MeersonSmithSSEP}.  Both follow directly from the
MFT equations, their boundary conditions, and the equilibrium relation
$F''=2D/\sigma$, and neither requires integrability or mirror symmetry of the
optimal path.  The virial identity reduces the calculation of the action to
the determination of the single function $r(\Lambda)$.  The time-reversal
relation supplies an independent structural relation and, in the KMP problem,
relates the scattering data at the two temporal endpoints.

For the KMP model we determined $r(\Lambda)$, and hence the rate function
$S(R)$, exactly by the ISM.  As in the SSEP \cite{MeersonSmithSSEP}, the
local-time constraint enters the integrable MFT equations as a point defect,
here of the Kaup--Newell type and equivalently of the AKNS type.  The annealed
problem then reduces to the scalar Wiener--Hopf factorization \eqref{eq:WH},
which gives $S(R)$ by quadratures for all $R>0$, under the assumption of a
mirror-symmetric optimal path.  The resulting large deviations differ
qualitatively from those of the SSEP.  Since the KMP energy is unbounded,
$S(R)$ is defined for all $R>0$.  It is analytic at the typical value
$R=\rho_0$, has the sublinear tail $S\simeq4\sqrt{R/\rho_0}$ at large $R$, and
diverges as $[\ln(1/R)]^{3/2}$ at $R\to0$, a tail shared with other KMP
problems \cite{BM2024interval,KMPmoments}.  The sublinear tail makes the
Legendre--Fenchel transform of $S$ infinite for $\Lambda>0$, and the
positive-$\Lambda$ part of the solution consists of two branches of local
extrema of $\Lambda R-S(R)$ joined at a fold.  The KMP action is not convex,
so the convexity proof of mirror symmetry available for the SSEP
\cite{MeersonSmithSSEP} does not apply.  In our full-line numerical solutions,
seeded with asymmetric perturbations, all converged runs returned the
mirror-symmetric solution over more than three decades of $R$, which strongly supports this
assumption.

The simple inclusion process \cite{SIP} is a natural next candidate, since its
MFT belongs to the same integrable family as the SSEP and the KMP model
\cite{BM2024}; an exact solution would require showing that the local-time
source again acts as an integrable point defect.  More generally, the virial identity and the
time-reversal relation hold for any lattice gas in equilibrium.  For the local
time in lattice gases that are not integrable, the virial identity reduces the
problem to a single number for each $\Lambda$, the final density $r(\Lambda)$
at the observation point, from which the complete large-deviation function
follows by one quadrature.  It would also be interesting to extend the
point-defect approach to other observables localized at a point.

\vspace{0.25cm}

\textbf{Acknowledgments}

\vspace{0.25cm}

{\sloppy
Our research is supported by the Israel Science Foundation (Grants
Nos.~1579/25 and 2651/23) and by the Binational Science Foundation through
Grant No.~2024162. NRS acknowledges support from the Golda Meir Fellowship.
We acknowledge the use of AI tools (ChatGPT by OpenAI and Claude by Anthropic) to assist with some derivations,
numerical calculations, plotting, and manuscript drafting. The AI-generated output was reviewed and checked by the authors, who take full
responsibility for the results presented in this work.\par}

\appendix
\numberwithin{equation}{section}
\renewcommand{\theequation}{\Alph{section}\arabic{equation}}

\refstepcounter{section}
\section*{Appendix A. Defect compatibility in the Kaup--Newell gauge}
\label{app:KNGauge}

In the Kaup--Newell gauge the defect matrix is constant and triangular, and it
can be derived by a short calculation.  Gauge transforming it gives the
time-dependent AKNS defect in
Eqs.~\eqref{eq:defect-gauge-relation}--\eqref{eq:C}.

The original fields $\rho$ and $v$ possess the Kaup--Newell Lax representation
\cite{KaupNewell} used in Refs.~\cite{BSMprl,BSMjstat}.  Let
$\zeta^2=2ik$, so that the asymptotic eigenvalues $\pm\zeta^2/2$ of
$U_{\mathrm{KN}}$ coincide with the eigenvalues $\pm ik$ of the AKNS matrix
$L$, and denote the two fluxes that appear in
Eqs.~\eqref{eq:u} and \eqref{eq:v} as
\begin{equation}
 J_\rho=\rho_x+2\rho^2v,
 \qquad
 J_v=-v_x+2\rho v^2,
 \label{eq:fluxes}
\end{equation}
respectively.  The scattering problem in the Kaup--Newell gauge is
\begin{align}
 (\Psi_{\mathrm{KN}})_x&=U_{\mathrm{KN}}\Psi_{\mathrm{KN}},
 &U_{\mathrm{KN}}&=
 \begin{pmatrix}
 -\zeta^2/2&-i\zeta v\\
 -i\zeta \rho&\zeta^2/2
 \end{pmatrix},
 \label{eq:KNU}\\
 (\Psi_{\mathrm{KN}})_t&=V_{\mathrm{KN}}\Psi_{\mathrm{KN}},
 &V_{\mathrm{KN}}&=
 \begin{pmatrix}
 -\zeta^4/2-\zeta^2\rho v&-i\zeta^3v-i\zeta J_v\\
 -i\zeta^3\rho-i\zeta J_\rho&\zeta^4/2+\zeta^2\rho v
 \end{pmatrix}.
 \label{eq:KNV}
\end{align}
The zero-curvature condition \eqref{eq:generic-zero-curvature}, applied to the matrices $U_{\mathrm{KN}}$ and $V_{\mathrm{KN}}$, reproduces Eqs.~\eqref{eq:u} and \eqref{eq:v}.
Writing the lower-left entry in terms of $J_\rho$ fixes the sign of the $\rho_x$
term directly from zero curvature.

We look for a sewing matrix $D_{\mathrm{KN}}$ that relates the auxiliary
vectors on the two sides of the origin,
\begin{equation}
 \Psi_{\mathrm{KN}}(0^+,t;\zeta)
 =D_{\mathrm{KN}}(t;\zeta)\Psi_{\mathrm{KN}}(0^-,t;\zeta).
 \label{eq:KNsewing}
\end{equation}
Differentiating Eq.~\eqref{eq:KNsewing} with respect to $t$ and using
$(\Psi_{\mathrm{KN}})_t=V_{\mathrm{KN},\pm}\Psi_{\mathrm{KN}}$ at $x=0^\pm$,
where $V_{\mathrm{KN},\pm}=V_{\mathrm{KN}}(0^\pm,t;\zeta)$, we obtain
$V_{\mathrm{KN},+}D_{\mathrm{KN}}\Psi_{\mathrm{KN}}(0^-)
=(\partial_tD_{\mathrm{KN}})\Psi_{\mathrm{KN}}(0^-)
+D_{\mathrm{KN}}V_{\mathrm{KN},-}\Psi_{\mathrm{KN}}(0^-)$.
Since this must hold for every solution $\Psi_{\mathrm{KN}}$, the sewing
\eqref{eq:KNsewing} is preserved by the temporal evolution if and only if
\begin{equation}
 \partial_tD_{\mathrm{KN}}=V_{\mathrm{KN},+}D_{\mathrm{KN}}
 -D_{\mathrm{KN}}V_{\mathrm{KN},-}.
 \label{eq:defectcompat-general}
\end{equation}
In the Kaup--Newell gauge we seek a time-independent solution, for which
Eq.~\eqref{eq:defectcompat-general} reduces to
\begin{equation}
 V_{\mathrm{KN},+}D_{\mathrm{KN}}
 -D_{\mathrm{KN}}V_{\mathrm{KN},-}=0.
 \label{eq:defectcompat}
\end{equation}

The one-sided matrices $V_{\mathrm{KN},\pm}$ follow from the mirror-symmetric
sewing conditions,
\begin{equation}
 \rho_+=\rho_-=\rho_*,\quad v_\pm=\pm\frac{\Lambda}{2},
 \quad J_{\rho,+}=J_{\rho,-}=0,\quad J_{v,+}=J_{v,-}\equiv J_{v*},
 \label{eq:sewingflux}
\end{equation}
where the subscripts $\pm$ denote values at $x=0^\pm$; the flux $J_v$ is
continuous because it is even in $x$.  Ordering Eq.~\eqref{eq:KNV} in powers
of $\zeta$, we write
$V_{\mathrm{KN},\pm}=\sum_{n=1}^{4}\zeta^nV^{(n)}_\pm$ with
\begin{equation}
 \begin{gathered}
 V^{(4)}_\pm=-\frac{\sigma_3}{2},\qquad
 V^{(3)}_\pm=\begin{pmatrix}0&\mp i\Lambda/2\\-i\rho_*&0\end{pmatrix},\\
 V^{(2)}_\pm=\mp\frac{\rho_*\Lambda}{2}\,\sigma_3,\qquad
 V^{(1)}_\pm=-iJ_{v*}E_{12},
 \end{gathered}
 \label{eq:Vorders}
\end{equation}
where $\sigma_3=\operatorname{diag}(1,-1)$ and
\[
E_{12}=\begin{pmatrix}
0 & 1\\
0 & 0
\end{pmatrix}.
\]
As in the AKNS case \cite{MeersonSmithSSEP}, we look for the simplest
rational form that tends to the identity at large $|\zeta|$,
\begin{equation}
 D_{\mathrm{KN}}(\zeta)=I+\frac{X}{\zeta},
 \qquad
 X=\begin{pmatrix}a&b\\c&d\end{pmatrix},
 \label{eq:DKNansatz}
\end{equation}
with constant entries.  Substituting Eq.~\eqref{eq:DKNansatz} into
Eq.~\eqref{eq:defectcompat} gives
\begin{equation}
 \left(V_{\mathrm{KN},+}-V_{\mathrm{KN},-}\right)
 +\frac{1}{\zeta}\left(V_{\mathrm{KN},+}X-XV_{\mathrm{KN},-}\right)=0,
 \label{eq:defectorders}
\end{equation}
and each power of $\zeta$ must vanish separately.

The $\zeta^3$ terms give
$V^{(3)}_+-V^{(3)}_--\frac12[\sigma_3,X]=-i\Lambda E_{12}
-\frac12[\sigma_3,X]=0$.  Since
$[\sigma_3,X]=\begin{pmatrix}0&2b\\-2c&0\end{pmatrix}$, this gives
$b=-i\Lambda$ and $c=0$.  The $\zeta^2$ terms give
\begin{equation}
 V^{(2)}_+-V^{(2)}_-+V^{(3)}_+X-XV^{(3)}_-
 =\begin{pmatrix}
 0&-\frac{i\Lambda}{2}(a+d)\\
 -i\rho_*(a-d)&0
 \end{pmatrix}=0,
\end{equation}
so that $a=d=0$.  Thus
\begin{equation}
 D_{\mathrm{KN}}(\zeta)=I-\frac{i\Lambda}{\zeta}E_{12}.
 \label{eq:elementaryD}
\end{equation}
The remaining orders are satisfied identically.  The $\zeta^1$ terms are
$V^{(1)}_+-V^{(1)}_-+V^{(2)}_+X-XV^{(2)}_-
=-\frac{\rho_*\Lambda}{2}(\sigma_3X+X\sigma_3)$, which vanishes because
$\sigma_3E_{12}=-E_{12}\sigma_3=E_{12}$.  The $\zeta^0$ terms are
$V^{(1)}_+X-XV^{(1)}_-\propto E_{12}^2=0$.  Hence the sewing matrix
\eqref{eq:elementaryD} solves Eq.~\eqref{eq:defectcompat}, and within the
form \eqref{eq:DKNansatz} it is unique.  The delta-function source therefore
does not destroy Kaup--Newell integrability in the mirror-symmetric sector.
By gauge equivalence, the AKNS defect \eqref{eq:DA} is compatible as well,
which is the result used in the main inverse-scattering calculation.

\refstepcounter{section}
\section*{Appendix B. Two small-tail asymptotics}
\label{app:SmallTails}

The leading small-$R$ asymptotic in Eq.~\eqref{eq:small-R-action} coincides
with the small-$m_2$ tail found in the separate problem of the second spatial
moment of a freely expanding KMP packet \cite{KMPmoments}:
\begin{equation}
 S(R)\simeq\frac{8\sqrt2}{3\pi}
 \left[\ln\!\left(\frac1R\right)\right]^{3/2},
 \qquad
 s(m_2)\simeq\frac{8\sqrt2}{3\pi}
 \left[\ln\!\left(\frac1{m_2}\right)\right]^{3/2}.
 \label{eq:two-small-tails}
\end{equation}
The initial conditions are very different.  The local-time problem starts
from an annealed uniform state, with infinite total energy, whereas the moment
problem starts from a quenched delta peak of unit energy.  The agreement is
therefore not a consequence of similar initial data.

For the local-time problem, put $\xi=-\Lambda\gg1$ and use the parameter $b$
introduced in Eq.~\eqref{eq:small-R-J}.  The leading relations are
\begin{equation}
 \frac{\xi^2\ee^{-b^2}}{b^2}=1,\qquad
 R\simeq\frac{4b}{\pi\xi},\qquad
 S\simeq\frac{4b^3}{3\pi}.
 \label{eq:appendix-local-tail}
\end{equation}
In the narrow-interval confinement problem used to establish the
$m_2\to0$ tail \cite{BM2024interval}, let $\kappa$ be the confined energy
fraction, $\mu\gg1$ its conjugate multiplier, and $K$ the large spectral
root.  Then
\begin{equation}
 \mu^2\kappa K^2\ee^{-K^2}=1,\qquad
 1-\kappa\simeq\frac{4K}{\pi\mu},\qquad
 s_\ell\simeq\frac{4K^3}{3\pi}.
 \label{eq:appendix-confinement-tail}
\end{equation}
The admissible confinement histories used for the matching upper bound have
\begin{equation}
 m_2^{\mathrm{trial}}\simeq
 \frac{16K^3}{3\pi^3\mu}.
 \label{eq:appendix-trial-moment}
\end{equation}
The corresponding lower bound gives the same leading action.

In both problems the spectral cutoff satisfies
\begin{equation}
 b^2,\ K^2=2\ln(\text{large multiplier})+O(\ln\ln(\text{large multiplier})),
 \label{eq:appendix-common-cutoff}
\end{equation}
and the action is $4/(3\pi)$ times the cube of that cutoff.  Powers of the
cutoff multiplying the inverse large multiplier do not affect the leading
relation between its logarithm and the logarithm of the small observable.
This gives Eq.~\eqref{eq:two-small-tails} in both cases.

The common structure can also be seen directly in the spectral logarithms,
which contain
\begin{equation}
 \ln\!\left(1+\frac{\xi^2\ee^{-k^2}}{k^2}\right)
 \quad\text{and}\quad
 \ln\!\left(1+\mu^2\kappa k^2\ee^{-k^2}\right),
 \label{eq:appendix-spectral-logs}
\end{equation}
respectively.  The different initial conditions and observables produce the
opposite algebraic factors $k^{-2}$ and $k^2$.  These factors shift the cutoff
only by $O(\ln\ln)$, while the common diffusive factor $\ee^{-k^2}$ fixes its
leading value.  Inside the active spectral interval the leading logarithm is
parabolic, and its integral is proportional to
$\int_0^K(K^2-k^2)\dd k=2K^3/3$.

Physically, both tails describe how diffusive leakage through a point-like
region is suppressed: energy from an equilibrium bath is prevented from
visiting the origin in the local-time problem, whereas a finite packet is
prevented from escaping it in the moment problem.  The two complete problems
are nevertheless not equivalent: the cutoff equations imply
\begin{equation}
 b^2+\ln b^2=2\ln\xi,
 \qquad
 K^2-\ln K^2=2\ln\mu+o(1),
 \label{eq:appendix-different-corrections}
\end{equation}
so their first logarithmic corrections already differ.  The coincidence in
Eq.~\eqref{eq:two-small-tails} is therefore a universality of the leading
extreme-leakage cost within KMP MFT.

\refstepcounter{section}
\section*{Appendix C. Numerical method}
\label{app:Numerics}

\phantomsection
\subsection*{C.1. Mirror-symmetric half-line calculation}
\label{app:NumSym}

The mirror-symmetric calculation was performed on the half-line
$0\leq x\leq L$, with the other half obtained by reflection.  The singular
source was imposed through the exact jump condition
\begin{equation}
 p_x(0^+,t)=-\frac{\Lambda}{2},
 \qquad
 v(0^\pm,t)=\pm\frac{\Lambda}{2},
 \label{eq:numerical-origin-bc}
\end{equation}
together with the zero-current condition
\begin{equation}
 \rho_x(0^+,t)-2\rho^2(0,t)p_x(0^+,t)=0.
 \label{eq:numerical-zero-flux}
\end{equation}

Each Chernykh--Stepanov sweep integrates $\rho$ forward in time for a given $p$,
and then $p$ backward from $p(x,1)=0$ for the resulting $\rho$.  The forward
step starts from the annealed condition
\begin{equation}
 \rho(x,0)=\frac{1}{1/\rho_0-p(x,0)}.
 \label{eq:numerical-initial-u}
\end{equation}
To achieve a better resolution of the narrow density peak at large $R$, we
used for the mirror-symmetric calculation a second implementation of the
fixed-$R$ Chernykh--Stepanov scheme.  It differs from the implementation
used for the first full-line tests of \hyperref[app:NumFull]{Appendix C.2} in two respects: a nonuniform
spatial grid, refined near the origin, replaces the uniform one, and
Crank--Nicolson steps on a fixed time grid clustered near both temporal
endpoints replace the adaptive BDF integration.

Both equations were discretized in conservative finite-volume form on the
nonuniform grid
\begin{equation}
 x_i=L\,\frac{\sinh(\beta i/N)}{\sinh \beta},\qquad i=0,\dots,N,
 \label{eq:numerical-grid}
\end{equation}
which concentrates nodes near the origin, where the density peak narrows as
$R$ grows.  Node $i$ carries the control volume between the midpoints of its
two neighbouring intervals, and node $0$ the half-cell $[0,h_0/2]$, where
$h_i=x_{i+1}-x_i$.  For the backward step we used $q(x,\tau)=p(x,1-\tau)$.  In
the half-cell at the origin the flux $q_x(0^+,\tau)=-\Lambda/2$ enters
exactly, which gives
\begin{equation}
 \dot q_0=
 \frac{2}{h_0}\left(\frac{q_1-q_0}{h_0}+\frac{\Lambda}{2}\right)
 +\rho(0,1-\tau)\left[\frac{\Lambda^2}{4}
 +\left(\frac{q_1-q_0}{h_0}\right)^2\right].
 \label{eq:numerical-origin-discretization}
\end{equation}
This is the discrete representation of the point source; as $h_0\to0$ the
last term tends to $\rho(0,1-\tau)\Lambda^2/2$.  In the $\rho$ equation the
current through $x=0$ vanishes by Eq.~\eqref{eq:numerical-zero-flux}.  Both
sweeps used the Crank--Nicolson scheme on the time levels
$t_n=[1-\cos(\pi n/N_t)]/2$, which cluster near $t=0$ and $t=1$ where the
corner layer of Eq.~\eqref{eq:terminal-layer-general} forms.  The first four
steps of each sweep were implicit Euler steps, which damp the start-up
oscillations of the Crank--Nicolson scheme.

To continue the large-$R$ branch, we prescribed $R$ and treated both the
space-time array $p(x,t)$ and $\Lambda$ as unknowns.  A Newton--Krylov method
was applied to the Chernykh--Stepanov fixed-point residual together with the
scalar constraint
\begin{equation}
 \int_0^1 \rho(0,t)\dd t-R=0.
 \label{eq:numerical-R-constraint}
\end{equation}
We started from a fixed-$\Lambda$ solution on the equilibrium-connected
branch and continued in $R$ through the fold up to $R=30$.  For $R<\rho_0$ we
continued from the uniform state downward in $R$.  The profiles in
Fig.~\ref{fig:optimal-profiles} were computed with $L=8$, $\beta=5$, $N=480$
(smallest spacing $h_0=1.1\times10^{-3}$, largest $0.083$), and $N_t=640$.
The scheme is second-order accurate.  At $R=30$ the computed $\Lambda$ was
$0.327076$, $0.327162$, $0.327178$, and $0.327184$ for $(N,N_t)=(120,160)$,
$(240,320)$, $(360,480)$, and $(480,640)$, converging to the exact value
$0.327191$.

\phantomsection
\subsection*{C.2. Full-line calculation with asymmetric seeds}
\label{app:NumFull}

The full-line calculation used the fixed-$R$ Newton--Krylov formulation of
the Chernykh--Stepanov iteration described in \hyperref[app:NumSym]{Appendix C.1}, in its original
implementation on a uniform grid, and the two halves of the spatial interval
were independent.  We took $L=8$, a spacing $\Delta x=0.2$, and 81 stored
time levels; the integrations between these levels were performed with an
adaptive implicit BDF method.  The unknowns were the full space-time array
$p(x,t)$ and $\Lambda$, with Eq.~\eqref{eq:numerical-R-constraint} appended
to the fixed-point equations.

With $q(x,\tau)=p(x,1-\tau)$, the backward equation is
\begin{equation}
 q_\tau=q_{xx}+2\rho q_x^2+\Lambda\delta(x).
 \label{eq:full-line-q}
\end{equation}
Let $q_0$ denote the value in the finite-volume cell containing the origin,
and define the two one-sided differences
\begin{equation}
 d_- =\frac{q_0-q_{-1}}{\Delta x},\qquad
 d_+ =\frac{q_1-q_0}{\Delta x}.
 \label{eq:full-line-slopes}
\end{equation}
The equation for that cell was
\begin{equation}
 \dot q_0=\frac{d_+-d_-}{\Delta x}
 +\rho(0,1-\tau)\left(d_+^2+d_-^2\right)
 +\frac{\Lambda}{\Delta x}.
 \label{eq:full-line-source}
\end{equation}
Thus the source imposes the required derivative jump without prescribing
either one-sided derivative separately.

At every continuation step, the initial Newton iterate was perturbed by the
odd field
\begin{equation}
 \delta p(x,t)=\varepsilon(1-t)\frac{x}{a}
 \exp\!\left(-\frac{x^2}{a^2}\right),\qquad a=2.
 \label{eq:odd-seed}
\end{equation}
This perturbation respects $p(x,1)=0$, decays at the spatial boundaries, and
does not alter the derivative jump at the origin.  Its sign selects one of
the two possible orientations of a putative symmetry-broken solution.  The
results of these tests are summarized in Sec.~\ref{sec:reflection-tests}.

As a diagnostic we monitored, at $t=1/2$, the odd half-mass
\begin{equation}
 A=\int_0^L\left[\rho(x,1/2)-\rho(-x,1/2)\right]\dd x,
 \label{eq:asymmetry-order-parameter}
\end{equation}
together with the maximum pointwise odd parts of $\rho$ and $p$.

On this uniform grid we continued from the typical value up to $R=4$ and down
to $R=0.1$, with additional seeds up to $\varepsilon=\pm0.05$ at $R=4$ and
$\pm0.2$ at $R=0.5$, $0.2$, and $0.1$.  The iteration always returned the
mirror-symmetric solution, with $|A|$ and the odd part of $\rho$ below
$10^{-9}$.  Beyond this range the coarse grid did not resolve the solution well
enough for a meaningful test.

To extend these tests to larger and smaller $R$, we repeated them with the
refined grid \eqref{eq:numerical-grid}, now applied symmetrically on both
sides,
\begin{equation}
 x_j=L\,\frac{\sinh(\beta j/N)}{\sinh\beta},\qquad -N\leq j\leq N,
 \label{eq:numerical-grid-full}
\end{equation}
with $L=8$, $\beta=5$, $N=240$ (smallest spacing $2.2\times10^{-3}$), and
$N_t=320$ time levels with the Crank--Nicolson scheme of
\hyperref[app:NumSym]{Appendix C.1}.  The node at $x=0$ carries a full control
volume, and the source enters it as in Eq.~\eqref{eq:full-line-source}, with
$\Delta x$ replaced by the local cell size.  Starting from fixed-$\Lambda$
solutions at $\Lambda=0.3$ and $\Lambda=-0.5$, we continued in $R$ up to
$R=30$ in 21 steps and down to $R=0.015$ in 13 steps.  An odd seed with
$\varepsilon=0.01$ was added to the predicted iterate at every step.  We then
perturbed the converged solutions at $R=4$, $10$, and $30$ by seeds with
$\varepsilon=0.05$, $0.2$, and $0.5$, and those at $R=0.1$, $0.05$, $0.02$,
and $0.015$ by seeds with $\varepsilon=0.2$ and $0.5$.  Because the problem is
invariant under $x\to-x$, a seed of the opposite sign is the mirror image of
one of these and needs no separate test.

In all these calculations the iteration converged to the mirror-symmetric
solution: $|A|<2\times10^{-10}$, and the largest odd parts of $\rho$ and $p$
over the whole history were below $2\times10^{-8}$ and $5\times10^{-10}$,
respectively.  The only exceptions were two cases in which the Newton--Krylov
iteration did not converge at all: the seed $\varepsilon=0.5$ at $R=30$ and
the continuation step to $R=0.01$.  Neither produced an asymmetric solution.
The converged multipliers agree with the exact values to within
$7\times10^{-4}$, for example $\Lambda=0.32714$ at $R=30$ (exact $0.32719$)
and $\Lambda=-219.93$ at $R=0.015$ (exact $-219.78$); the residual deviation
comes from the first-order representation of the source in a single cell.

These calculations show that the symmetric branch is locally attractive to
the fixed-$R$ solver over $0.015\leq R\leq30$, even when the iteration is
deliberately started away from the symmetric subspace.


\begin{thebibliography}{99}

\bibitem{MeersonSmithSSEP}
B. Meerson and N. R. Smith,
``Inverse Scattering Method Solves the Problem of Full Statistics of Local
Time in the Symmetric Simple Exclusion Process,''
\href{https://arxiv.org/abs/2612.30150}{arXiv:2612.30150}.

\bibitem{BertiniRMP}
L. Bertini, A. De Sole, D. Gabrielli, G. Jona-Lasinio, and C. Landim,
``Macroscopic fluctuation theory,''
Rev. Mod. Phys. \textbf{87}, 593 (2015).
\doi{10.1103/RevModPhys.87.593}.

\bibitem{Spohn} 
H. Spohn, Large Scale Dynamics of Interacting Particles
(Springer-Verlag, New York, 1991).
\doi{10.1007/978-3-642-84371-6}.

\bibitem{Levy1940}
P. L\'evy, ``Sur certains processus stochastiques homog\`enes,''
Compos. Math. \textbf{7}, 283 (1940).

\bibitem{Wilemski1973}
G. Wilemski and M. Fixman,
``General theory of diffusion-controlled reactions,''
J. Chem. Phys. \textbf{58}, 4009 (1973).
\doi{10.1063/1.1679757}.

\bibitem{Benichou2005}
O. B\'enichou, M. Coppey, J. Klafter, M. Moreau, and G. Oshanin,
``Mean joint residence time of two Brownian particles in a sphere,''
J. Phys. A: Math. Gen. \textbf{38}, 7205 (2005).
\doi{10.1088/0305-4470/38/33/001}.

\bibitem{Burenev2023}
I. N. Burenev, S. N. Majumdar, and A. Rosso,
``Local time of a system of Brownian particles on the line with steplike
initial condition,''
Phys. Rev. E \textbf{108}, 064113 (2023).
\doi{10.1103/PhysRevE.108.064113}.

\bibitem{SmithMeerson2024}
N. R. Smith and B. Meerson,
``Macroscopic fluctuation theory of local time in lattice gases,''
Physica A \textbf{639}, 129616 (2024).
\doi{10.1016/j.physa.2024.129616}.

\bibitem{Agranov2019}
T. Agranov, P. L. Krapivsky, and B. Meerson,
``Occupation-time statistics of a gas of interacting diffusing particles,''
Phys. Rev. E \textbf{99}, 052102 (2019).
\doi{10.1103/PhysRevE.99.052102}.

\bibitem{Landim1992}
C. Landim,
``Occupation Time Large Deviations for the Symmetric Simple Exclusion Process,''
Ann. Probab. \textbf{20}, 206--231 (1992).
\doi{10.1214/aop/1176989802}.

\bibitem{ChangLandimLee2004}
C.-C. Chang, C. Landim, and T.-Y. Lee,
``Occupation Time Large Deviations of Two-Dimensional Symmetric Simple Exclusion Process,''
Ann. Probab. \textbf{32}, 661--691 (2004).
\doi{10.1214/aop/1079021460}.

\bibitem{Liggett} 
T. M. Liggett, Stochastic Interacting Systems: Contact, Voter,
and Exclusion Processes (Springer, New York, 1999).
\doi{10.1007/978-3-662-03990-8}.

\bibitem{KipnisLandim} 
C. Kipnis and C. Landim, Scaling Limits of Interacting Particle
Systems (Springer, New York, 1999).
\doi{10.1007/978-3-662-03752-2}.

\bibitem{KMP}
C. Kipnis, C. Marchioro, and E. Presutti,
``Heat flow in an exactly solvable model,''
J. Stat. Phys. \textbf{27}, 65 (1982).
\doi{10.1007/BF01011740}.

\bibitem{SIP}  C. Giardinà, F. Redig, and K. Vafayi, ``Correlation inequalities
for interacting particle systems with duality,'' J. Stat. Phys. \textbf{141}, 242
(2010). \doi{10.1007/s10955-010-0055-0}.

\bibitem{AblowitzSegur}
M. J. Ablowitz and H. Segur,
\emph{Solitons and the Inverse Scattering Transform}
(SIAM, Philadelphia, 1981).
\doi{10.1137/1.9781611970883}.

\bibitem{Novikov}
S. Novikov, S. V. Manakov, L. P. Pitaevskii, and V. E. Zakharov,
\emph{Theory of Solitons: The Inverse Scattering Method}
(Consultants Bureau, New York, 1984).

\bibitem{BSMprl}
E. Bettelheim, N. R. Smith, and B. Meerson,
``Inverse Scattering Method Solves the Problem of Full Statistics of
Nonstationary Heat Transfer in the Kipnis--Marchioro--Presutti Model,''
Phys. Rev. Lett. \textbf{128}, 130602 (2022).
\doi{10.1103/PhysRevLett.128.130602}.

\bibitem{MallickMoriyaSasamoto}
K. Mallick, H. Moriya, and T. Sasamoto,
``Exact Solution of the Macroscopic Fluctuation Theory for the Symmetric
Exclusion Process,''
Phys. Rev. Lett. \textbf{129}, 040601 (2022).
\doi{10.1103/PhysRevLett.129.040601}.

\bibitem{BSMjstat}
E. Bettelheim, N. R. Smith, and B. Meerson,
``Full statistics of nonstationary heat transfer in the
Kipnis--Marchioro--Presutti model,''
J. Stat. Mech. (2022) 093103.
\doi{10.1088/1742-5468/ac8a4d}.

\bibitem{KLD2023} A. Krajenbrink and P. Le Doussal, ``Crossover from the macroscopic fluctuation theory to the Kardar--Parisi--Zhang equation controls the large deviations beyond Einstein's diffusion,'' Phys. Rev. E \textbf{107}, 014137 (2023). \doi{10.1103/PhysRevE.107.014137}.

\bibitem{MMS2024}
K. Mallick, H. Moriya, and
T. Sasamoto,
``Exact solutions to macroscopic fluctuation theory through classical integrable systems,''
J. Stat. Mech.  (2024) 074001.
\doi{10.1088/1742-5468/ad485e}.

\bibitem{BM2024}
E. Bettelheim and B. Meerson,
``Complete integrability of the problem of full statistics of nonstationary
mass transfer in the simple inclusion process,''
Phys. Rev. E \textbf{110}, 014101 (2024).
\doi{10.1103/PhysRevE.110.014101}.

\bibitem{KLD2026}
A. Krajenbrink and P. Le Doussal, ``Integrability and exact large deviations of the weakly asymmetric exclusion process,'' Phys. Rev. E \textbf{113}, 014114 (2026). \doi{10.1103/2669-rskg}.

\bibitem{Cantini2026}
L. Cantini, ``An integrable approach to macroscopic fluctuation theory for the multispecies SSEP,'' \href{https://arxiv.org/abs/2606.27186}{arXiv:2606.27186}.

\bibitem{AKNS} M. J. Ablowitz, D. J. Kaup, A. Newell, and H. Segur, ``The inverse scattering transform--Fourier analysis for nonlinear problems,'' Studies in Applied Math. \textbf{53}, 249 (1974). \doi{10.1002/sapm1974534249}.

\bibitem{KaupNewell}
D. J. Kaup and A. C. Newell,
``An exact solution for a derivative nonlinear Schr\"odinger equation,''
J. Math. Phys. \textbf{19}, 798 (1978).
\doi{10.1063/1.523737}.

\bibitem{Derrida2007}  B. Derrida, ``Non-equilibrium steady states: fluctuations and large deviations of the density and of the current,'' J. Stat. Mech. (2007) P07023. \doi{10.1088/1742-5468/2007/07/P07023}.

\bibitem{DG2009b} B. Derrida and A. Gerschenfeld, ``Current fluctuations in one-dimensional diffusive systems with a step initial density profile,'' J. Stat. Phys. \textbf{137}, 978 (2009). \doi{10.1007/s10955-009-9830-1}.

\bibitem{TouchetteLF}
H. Touchette,
``Legendre--Fenchel transforms in a nutshell,'' unpublished notes (2005),
\url{https://appliedmaths.sun.ac.za/~htouchette/archive/notes/lfth2.pdf}.

\bibitem{Fock}
V. Fock,
``Bemerkung zum Virialsatz,''
Z. Phys. \textbf{63}, 855 (1930).
\doi{10.1007/BF01339281}.

\bibitem{Derrick1964}
G. H. Derrick,
``Comments on nonlinear wave equations as models for elementary particles,''
J. Math. Phys. \textbf{5}, 1252 (1964).
\doi{10.1063/1.1704233}.

\bibitem{Pohozaev1965}
S. I. Pohozaev,
``Eigenfunctions of the equation $\Delta \rho+\lambda f(\rho)=0$,''
Sov. Math. Dokl. \textbf{6}, 1408 (1965).

\bibitem{FaddeevTakhtajan}
L. D. Faddeev and L. A. Takhtajan,
\emph{Hamiltonian Methods in the Theory of Solitons}
(Springer-Verlag, Berlin, 1987).
\doi{10.1007/978-3-540-69969-9}.

\bibitem{Caudrelier}
V. Caudrelier,
``On a systematic approach to defects in classical integrable field
theories,''
Int. J. Geom. Methods Mod. Phys. \textbf{5}, 1085 (2008).
\doi{10.1142/S0219887808003223}.

\bibitem{Noble}
B. Noble,
\emph{Methods Based on the Wiener--Hopf Technique for the Solution of Partial
Differential Equations} (Pergamon Press, New York, 1958).

\bibitem{DLMF}
F. W. J. Olver, A. B. Olde Daalhuis, D. W. Lozier, B. I. Schneider,
R. F. Boisvert, C. W. Clark, B. R. Miller, B. V. Saunders, H. S. Cohl, and
M. A. McClain (Eds.), \emph{NIST Digital Library of Mathematical Functions},
Sec.~4.13, \url{https://dlmf.nist.gov/4.13}.

\bibitem{BM2024interval}
E. Bettelheim and B. Meerson,
``Full statistics of regularized local energy density in a freely expanding
Kipnis--Marchioro--Presutti gas,''
J. Stat. Mech. (2024) 113204.
\doi{10.1088/1742-5468/ad8b39}.

\bibitem{KMPmoments}
T. Schorlepp, B. Meerson, and P. V. Sasorov,
``Large deviations of spatial moments of the Kipnis--Marchioro--Presutti
lattice gas following a localized energy release,''
\href{https://arxiv.org/abs/2611.15739}{arXiv:2611.15739}.

\bibitem{ChernykhStepanov}
A. I. Chernykh and M. G. Stepanov,
``Large negative velocity gradients in Burgers turbulence,''
Phys. Rev. E \textbf{64}, 026306 (2001).
\doi{10.1103/PhysRevE.64.026306}.

\end{thebibliography}
\end{document}